\pdfoutput=1

\documentclass[letterpaper]{article} 
\usepackage[preprint]{aaai2027}  
\usepackage[hyphens]{url}  
\usepackage{graphicx} 
\usepackage{natbib}  
\usepackage{caption} 
\usepackage{latexsym}
\usepackage[utf8]{inputenc}
\usepackage{microtype}
\usepackage{tablefootnote}
\usepackage{amsmath}
\usepackage[capitalize,noabbrev]{cleveref}
\usepackage{xcolor}
\usepackage{amssymb}
\usepackage{makecell}

\newcommand{\Pass}{\textcolor{green!50!black}{$\checkmark$}}
\newcommand{\Fail}{\textcolor{red!80!black}{$\times$}}

\newcommand{\Exact}{\textsc{U-CC-Exact}}
\newcommand{\ExactP}{\textsc{U-CC-Exact}$(\kappa>0)$}
\newcommand{\Greedy}{\textsc{U-CC-Greedy}}
\newcommand{\LP}{\textsc{U-CC-LP}}
\newcommand{\ExactMonroe}{\textsc{U-Monroe-Exact}}
\newcommand{\EExactMonroe}{\textsc{E-Monroe-Exact}}
\newcommand{\Baseline}{\textsc{Baseline}}
\newcommand{\ECCExact}{\textsc{E-CC-Exact}}
\newcommand{\GreedyMonroe}{\textsc{E-Monroe-Greedy}}
\newcommand{\UGreedyMonroe}{\textsc{U-Monroe-Greedy}}
\newcommand{\BaselineReassign}{\textsc{Baseline + reassign}}
\newcommand{\BaselineEMonroeReassign}{\textsc{Baseline + E-Monroe-Exact reassign}}
\newcommand{\BaselineCCReassign}{\textsc{Baseline + CC reassign}}

\title{GenerativeCC: Chamberlin--Courant Elections with Generative Social Choice}

\author{
    Aaron Sandoval\textsuperscript{\rm 1},
    Phil Blandfort\textsuperscript{\rm 2}
}
\affiliations{
    \textsuperscript{\rm 1}Independent\\
    \textsuperscript{\rm 2}Predictably Weird\\
    aaron.sandoval10@gmail.com, predictablyweird.com
}

\begin{document}
\maketitle

\begin{abstract}
Large language models (LLMs) present new opportunities for virtual democracy systems to faithfully condense and represent populous and diverse constituencies.
However, prior systems have limitations such as losing diversity by selecting a single statement, only testing on very small groups, or enforcing excessive constraints that limit representativeness.
We build GenerativeCC, an LLM-based system that compresses many free-form participant opinions into a small weighted slate of representative statements.
The pipeline (i) summarizes and embeds individual opinions, (ii) generates candidate representative statements, (iii) estimates participant agreement with statements using virtual voters, and (iv) selects a slate using a multiwinner range voting algorithm, where each voter is assigned to one slate member, and each weight is proportional to the quantity of assigned voters.
On a dataset of 100 opinions, GenerativeCC outperforms the most closely related method from previous literature across all egalitarian and utilitarian social welfare functions.
Performance is improved mostly because more voters evaluate more candidates, enabling broader optimization.
While the pipeline runs in exponential time, we demonstrate that multiple polynomial-time alternatives achieve similar performance.
GenerativeCC is a practical starting point for virtual democracy systems that represent diverse opinions.

Code and data are available at {\urlstyle{tt}\url{https://github.com/aaron-sandoval/generativecc-public}}
\end{abstract}

\begin{figure}[t]
  \includegraphics[width=0.95\columnwidth]{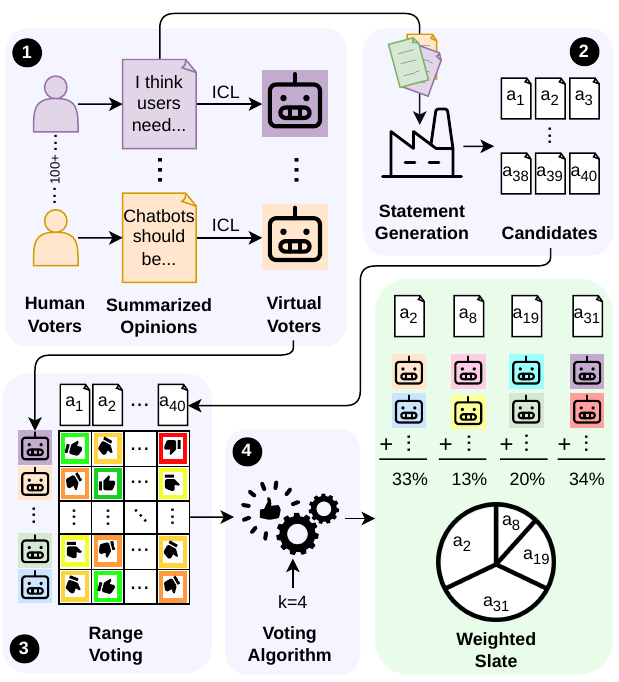}
  \caption{Overview of GenerativeCC.
  (1) Virtual voters learn to represent individual human opinions using in-context learning (ICL).
  (2) Candidate representative statements are generated from the full population and from clusters of similar voters.
  (3) Virtual voters evaluate candidate statements.
  (4) A voting algorithm selects a weighted slate of representative statements.}
  \label{fig:functionality}
\end{figure}

\section{Introduction}

Recent progress in AI creates both risks and opportunities for collective decision-making \citep{landemore}.
One promising direction is \emph{virtual democracy}, in which AIs represent a human constituency and their opinions are aggregated to inform decisions \citep{noothigattu-2018, kahng-virtual-democracy, freedman-kidney-exchange}.
Recent work has extended this paradigm beyond fixed decision spaces, building systems that include large language models (LLMs) to generate and evaluate candidates in the form of natural language statements \citep{bakker-consensus, habermas-machine, gsc-next-gen}.
\citet{fish-v2} build one such system and suggest applications in the large-scale alignment of general-purpose AI.
They build their system primarily to satisfy a novel social choice axiom.
We focus specifically on large-scale pluralistic alignment and use social welfare functions (SWFs) instead of social choice axioms as the primary performance measures.

We design and evaluate \emph{GenerativeCC}, a generative system based on the utilitarian Chamberlin--Courant (CC) voting rule for multiwinner elections \citep{chamberlin-courant} using range ballots.
As illustrated in \Cref{fig:functionality}, LLMs generate a pool of candidate statements seeded by participants' natural language opinions.
Each participant is represented by a \emph{virtual voter}, an LLM given that participant's opinions as context.
Virtual voters fill out \emph{range ballots}, scoring every candidate by their level of agreement from 0--4.
Under the CC rule, a slate of \(k\) winners is selected, and each voter is assigned their favorite winner as their representative.
A voter's utility is their score for their representative.
For downstream applications, each winner is weighted proportionally to their number of assigned voters.
The utilitarian CC rule selects the slate and assignment that maximize total utility.
Because each voter counts only their favorite winner, this rule suits our goal of representing diverse views, rather than selecting statements with the broadest appeal \citep{faliszewski-multiwinner-2017, lu-boutilier-2011}.

We use the generative social choice system of \citet{fish-v2} as our baseline.
Relative to their work, GenerativeCC makes two main changes.
First, we allow slate members to represent unequal fractions of the population, rather than enforcing equal constituency sizes. In other words, we use (or approximate) the CC voting rule rather than the Monroe rule \citep{monroe-1995}.
Second, we evaluate all voters against all generated candidate statements, yielding a full \emph{utility matrix} and enabling global slate optimization.
These changes allow for separation of statement generation from slate selection and testing of a broader set of voting algorithms.

We find that GenerativeCC significantly improves over the pipeline of \citet{fish-v2} across all tested utilitarian and egalitarian SWFs.
Polynomial-time approximations of the utilitarian CC rule show only slightly worse performance on this dataset.
We perform ablation studies which indicate that the improved performance is primarily due to the full utility matrix, with other changes having a smaller impact.
GenerativeCC has applications in virtual democracy and automated deliberation systems, and can also serve simply as a tool to fairly summarize large collections of free-form opinions.

\paragraph{Our main contributions are:}
\begin{itemize}
    \item We present GenerativeCC, an LLM-based pipeline that combines statement generation, virtual voter utility estimation, and multiwinner range voting.
    On the chatbot personalization dataset of \citet{fish-v2}, we show that this pipeline improves over the closest prior approach across several SWFs.
    \item We evaluate several utilitarian and egalitarian voting algorithms on the chatbot personalization dataset and find that (i) the main limitation of the baseline system is that it queries a minimal portion of the utility matrix, and its performance gap can be mostly remediated with relatively few additional queries; (ii) algorithms that compute a polynomial-time greedy approximation of the Monroe rule (such as the baseline) perform poorly; and (iii) algorithms that compute a polynomial-time approximation of the CC rule perform well, producing near-identical results to exponential-time exact solutions.
    This suggests that \textsc{CC} voting algorithms offer the most scalability and mean performance for representing large populations, though testing on more datasets is necessary.
\end{itemize}

\section{Pipeline}

\subsection{Problem Formulation}
\label{sec:problem-formulation}

We solve the task of compressing a large set of opinions into a small weighted slate of representative statements.
Let \(N=\{1,\ldots,n\}\) be a set of voters, each representing one participant, let \(O=(o_1,\ldots,o_n)\) be summaries of the participants' free-form opinions on a topic, and let \(k \ll n\) be the desired slate size.
The pipeline generates a set \(A=\{a_1,\ldots,a_m\}\) of \(m \ge k\) candidate statements from \(O\), indexed by \([m]=\{1,\ldots,m\}\).
As in \citet{fish-v2}, it then selects a slate \(W\subseteq A\) of \(k\) statements together with an assignment \(\omega:N\to W\) mapping each voter to one statement on the slate.
As in the Chamberlin--Courant rule \citep{chamberlin-courant, skowron-2015}, each statement \(a\in W\) is weighted by the fraction of voters assigned to it, \(|\omega^{-1}(a)|/n\), where \(\omega^{-1}(a)=\{i\in N:\omega(i)=a\}\).

\paragraph{Objective}
Following \citet{chamberlin-courant,fish-v2}, we model a voter's utility as their level of agreement with their assigned statement.
GenerativeCC uses a utilitarian objective (other objectives are explored in \Cref{sec:algorithms}).

\subsection{Algorithm}

\begin{enumerate}
    \item Use participant opinions to generate the candidate statements \(A\).
    \begin{enumerate}
        \item Summarize each participant's free-form opinion as \(o_i\), of roughly standard length.
        In our case study, we reuse the summaries from \citet{fish-v2}, each under 50 words.
        \item Embed each summary and perform k-means on the embedding vectors to cluster opinions.
        \item Generate candidate statements from the full population and from individual clusters.
        See \Cref{sec:statement-generation} for details.
    \end{enumerate}

    \item Compute the utility matrix \(U\in \mathbb{R}^{n\times m}\) over voters \(N\) and candidate statements \(A\).\footnote{The method for computing \(U\) is nearly identical to that of \citet{fish-v2}.
    The main differences are that we compute utilities only after all statements are generated, we compute the full matrix \(U\), and we use a different LLM.}
    \begin{enumerate}
        \item Represent each participant with a virtual voter, implemented using in-context learning \citep{xie-in-context-learning-2021} with GPT-4o mini.
        The prompt includes \(o_i\) and ends with candidate \(a_j\), requesting a 0--4 Likert score.
        \item For each pair \((i,j)\), compute the expected Likert score \(U_{ij}\) assigned by the virtual voter \(i\) to the candidate \(a_j\) by taking the mean weighted by token probability over the responses 0--4.
        We treat this expected score as voter \(i\)'s agreement with \(a_j\).
        \item Repeat steps (a) and (b) for all \(i\in N\) and \(j\in[m]\).
    \end{enumerate}

    \item Apply a voting algorithm to \(U\) to select a winning slate \(W\subseteq A\) of size \(k\) and an assignment \(\omega:N\to W\).
    \begin{enumerate}
        \item Unless otherwise noted, we select the slate that maximizes total utility using an exact integer program (IP) solved with PuLP/CBC \citep{pulp, john_forrest_cbc}.
        We compare several alternative voting algorithms in \Cref{sec:voting-algorithms}.
    \end{enumerate}
\end{enumerate}

\subsection{Statement Generation Details}
\label{sec:statement-generation}

We generate candidates in three stages: (i) embed each opinion summary with OpenAI's \texttt{text-embedding-3-small}, (ii) cluster voters into \(k\) clusters with k-means on these embeddings, and (iii) generate statements seeded by each cluster and by the whole population.
Given a set of opinions, we generate candidates in two ways.

\paragraph{Single-statement generator}
Generate one statement intended to represent the set of opinions; we run this generator twice.

\paragraph{Batch generator}
Generate five statements at once, prompted to jointly represent the set of opinions as well as possible.

We apply both generators once to the set of all opinions and once to each of the \(k\) clusters.
Using the default \(n=100, k=5\) in our experiments, this yields
\[
\begin{aligned}
m&= \\
&(2\,\text{from single\text{-}statement generator} \\
&\quad + 5\,\text{from batch generator}) \\
&\times (1\,\text{population} + 5\,\text{clusters}) \\
&= 42\,\text{candidate statements}
\end{aligned}
\]
We use GPT-4o with temperature 1 for all generative queries.
Across 10 runs, all four generation methods contribute statements that get selected into a slate.
\Cref{app:statement-origin} reports the breakdown by generator.

\subsection{LLM Inference Costs}
\label{sec:inference-costs}

\paragraph{General comparison}
\Cref{tab:llm-call-comparison} counts each type of LLM call made by GenerativeCC and by the pipeline of \citet{fish-v2}.
For a general comparison, we express these counts in terms of the number of voters \(n\), the number of generated candidates \(m\), and the slate size \(k\).
Three phases in the pipelines include LLM calls.
\begin{enumerate}
    \item \emph{Clustering voters.}
    GenerativeCC embeds each of the \(n\) opinion summaries once and clusters the embeddings.
    The baseline instead makes discriminative queries where virtual voter \(i'\) scores the summary of participant \(i\), and the result is taken as a measure of similarity.
    \(n(k+2)-3k\) discriminative queries are made in this phase.
    \item \emph{Generating candidates.}
    Each of the baseline's generative queries produces one statement, so it makes \(m\) generative queries.
    GenerativeCC produces seven statements for every three generative queries (two single-statement queries and one batch query that returns five statements), so it makes \(3m/7\) generative queries.
    \item \emph{Scoring candidates.}
    GenerativeCC produces a full utility matrix with \(nm\) discriminative queries.
    The baseline interleaves generation with slate selection (\Cref{sec:algorithms}): in each round, only the voters not yet assigned score the \(m/k\) new candidates.
    \(\frac{1}{2} n m (1 + 1/k)\) discriminative queries are made in this phase.
\end{enumerate}

At matched \(n\), \(m\), and \(k\), GenerativeCC makes fewer generative queries, but the mean number of output tokens per query is higher.
It also makes fewer than twice as many discriminative queries.

\paragraph{Case study}
In our case study (\(n=100\), \(k=5\)), the two pipelines generate different numbers of candidates.
GenerativeCC applies its generators to \(k+1\) sets of opinions (\Cref{sec:statement-generation}), giving \(m=7(k+1)=42\), while each of the baseline's six generators makes one generative query per round, giving \(m=6k=30\).\footnote{We measure how this difference in \(m\) affects performance in \Cref{app:statement-ablation-details}.}
The right half of \Cref{tab:llm-call-comparison} gives the resulting call counts.

\begin{table*}[t]
\centering
{\small
\begin{tabular}{@{}l|cc|cc@{}}
\hline
& \multicolumn{2}{c|}{General} & \multicolumn{2}{c}{Case study (\(n=100\), \(k=5\))} \\
\cline{2-3}\cline{4-5}
Type of LLM Call & GenerativeCC & Baseline & GenerativeCC (\(m=42\)) & Baseline (\(m=30\)) \\
\hline
Get opinion embedding & $n$ & -- & 100 & -- \\
Score an opinion summary & -- & $n(k+2) - 3k$ & -- & 685 \\
Generate candidates & $3m/7$ & $m$ & 18 & 30 \\
Score a candidate & $nm$ & $\frac{1}{2} n m (1 + 1/k)$ & 4200 & 1800 \\
\hline
All discriminative queries & $nm$ & $n(k+2) - 3k + \frac{1}{2} n m (1 + 1/k)$ & 4200 & 2485 \\
\hline
\end{tabular}}
\caption{Number of LLM calls for different types of requests for running the full pipeline of GenerativeCC and of the baseline \citep{fish-v2}.
Left: general counts, where \(n\) is the number of voters, \(m\) the number of generated candidates, and \(k\) the slate size.
Right: counts in our case study, where the two pipelines generate different numbers of candidates (\Cref{sec:inference-costs}).
Both scoring rows are discriminative queries.}
\label{tab:llm-call-comparison}
\end{table*}

\section{Case Study Experiments}

We evaluate our full pipeline on the chatbot personalization dataset of \citet{fish-v2}.
Throughout, we compare against results obtained by running their pipeline under matched model choices.

\subsection{Input Data}

The chatbot personalization dataset contains free-form opinions collected in a survey of a representative sample of 100 U.S.\ residents.
The survey also asks participants to score seven seed statements on the topic on a 0--4 Likert scale.
For details, see Section 5 of \citet{fish-v2}.

Rather than using the original free-form opinions directly, we use the summarized opinions released by \citet{fish-v2}.\footnote{The original data are available at \url{https://github.com/generative-social-choice/chatbot_personalization}.}

\subsection{Baseline}

We run the pipeline of \citet{fish-v2} with two modifications for a cleaner comparison:
\begin{enumerate}
    \item We start from their released summaries rather than re-running the summarization step.
    \item We use GPT-4o for generative queries and GPT-4o mini for discriminative queries, matching the model choices in our own pipeline.
\end{enumerate}

\subsection{Social Welfare Functions}
\label{sec:metrics}

For each run, we compute the social welfare functions of mean utility, mean utility among the bottom 50\% of voters, minimum utility, the Gini coefficient \citep{gini}, and mean log utility.
The latter is proportional to the Nash welfare function \citep{nash-welfare}.
Voter utility is assumed equal to the Likert score returned by the virtual voter's discriminative query for their assigned statement.

We produce multiple samples using each method and use bootstrapping to estimate confidence intervals of mean performance.
The number of runs differs across methods and is reported in the result figures.

\section{Case Study Results}

\begin{figure}[t]
  \centering
  \includegraphics[width=\columnwidth]{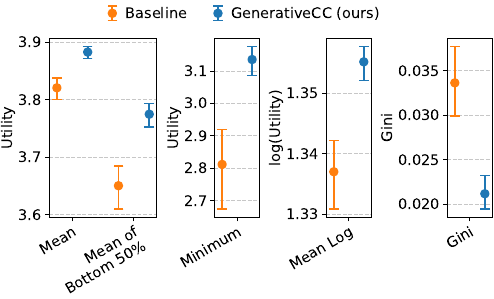}
  \caption{GenerativeCC outperforms the most closely related approach from \citet{fish-v2} on five utilitarian and egalitarian social welfare functions.}
  \label{fig:swf-main}
\end{figure}

\begin{figure}[t]
  \centering
  \includegraphics[width=\columnwidth]{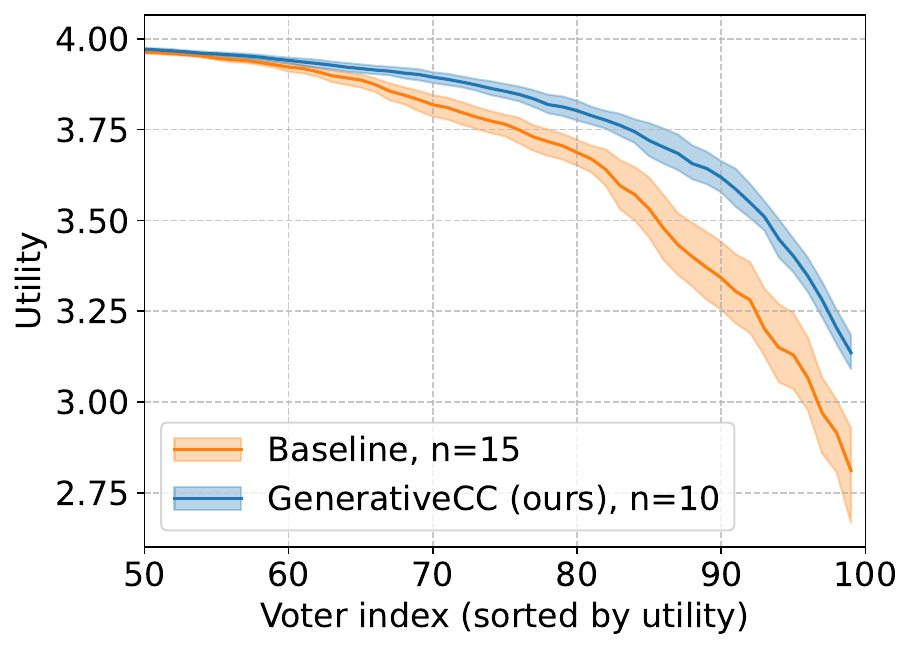}
  \caption{Mean sorted vector of voter utilities (lines) with 95\% confidence intervals (bands) on the chatbot personalization dataset.
  Only the bottom 50\% of voters are shown; the upper 50\% are visually indistinguishable at this scale.}
  \label{fig:mth-happiest-main}
\end{figure}

\paragraph{Overall performance}
Across the SWFs we consider, GenerativeCC outperforms the baseline of \citet{fish-v2} (\Cref{fig:swf-main}).
Both distributions are similar in the top half, but a difference grows in the lower tail (\Cref{fig:mth-happiest-main}), indicating superior performance by both egalitarian and utilitarian standards.

\paragraph{Ablation studies}
To investigate the mechanisms behind the performance gap, we run a series of ablation studies.
\Cref{sec:voting-algorithms} documents ablations on the voting algorithms, where we find this to be the dominant source of the performance difference.
The remaining ablations find relatively small contributions from all other pipeline improvements.
In \Cref{app:statement-ablation-details} we ablate the difference in \(m\) between pipelines.
In \Cref{app:embedding-ablation-details}, we ablate the change in opinion similarity measure.
We do not run any study varying model selection, but we believe model selection unlikely to be a major contributor to the performance difference.
While \citet{fish-v2} use three variants of GPT-4, all of our experiments, including those on their pipeline, use GPT-4o mini and GPT-4o.
It is possible that this could account for a small difference, but only if either pipeline were overfit to the particular models used to test them.

\section{Voting Algorithms}
\label{sec:voting-algorithms}

We compare voting algorithms independently of the rest of the pipeline.
In GenerativeCC, a voting algorithm selects candidates in a multiwinner election and maps each voter to exactly one winner.
We implement voting algorithms for range ballots and evaluate them on the social welfare functions in \Cref{sec:metrics}.
\Cref{app:axioms} additionally evaluates some algorithms against a set of social choice axioms.
\Cref{tab:time-complexity} shows the time complexity for our implementation of each algorithm.

\subsection{Algorithms}
\label{sec:algorithms}

We evaluate \textsc{CC} algorithms as candidates for GenerativeCC, and \textsc{Monroe} algorithms as ablations relative to the baseline of \citet{fish-v2}.
Most of these algorithms sit in a three-dimensional design space, parametrized by the objective function, the constituency size constraint, and the solution method (\Cref{tab:algorithm-space}).
Their names list their coordinates in this order, e.g.\ \Exact{} maximizes total utility exactly under the CC rule.
The remaining algorithms do not fit this space and are described afterwards.

\begin{table*}[t]
\centering
\begin{tabular}{ll|ccc}
\hline
\textit{Rule} & \textit{Method} & Utilitarian & Kolm--Pollak & Egalitarian \\
\hline
CC & Exact & \Exact{} & \ExactP{} & \ECCExact{} \\
 & Greedy & \Greedy{} & -- & -- \\
 & LP & \LP{} & -- & -- \\
\hline
Monroe & Exact & \ExactMonroe{} & -- & \EExactMonroe{} \\
 & Greedy & \UGreedyMonroe{} & -- & \GreedyMonroe{} \\[3pt]
 & \makecell[l]{Interleaved\\Greedy} & -- & -- & \Baseline{} \\[2pt]
\hline
\end{tabular}
\caption{Specification and names of most of the tested voting algorithms within a 3-dimensional design space: objective function (columns), constituency size constraint (\textit{Rule}), and solution method (\textit{Method}). \textit{Objective function}: \textsc{U} indicates total utility, \textsc{E} indicates leximin, and \textsc{U} with \((\kappa>0)\) indicates the Kolm--Pollak EDE \citep{pollak-1971, kolm-1976}. \textit{Rule}: \textsc{Monroe} algorithms require equal numbers of voters assigned to each candidate; \textsc{CC} algorithms apply no such constraint. \textit{Method}: \textsc{Exact} solves the optimization problem exactly; \textsc{Greedy} solves it approximately with \(k\) greedy steps; \textsc{LP} solves it approximately with linear programming; and \Baseline{} solves it approximately with a bespoke greedy selection interleaved with candidate generation. We show results for the named entries.}
\label{tab:algorithm-space}
\end{table*}

\paragraph{Objective function}
Utilitarian (U-) algorithms maximize the total utility \(\sum_i U_{i,\omega(i)}\) of the assignment.
Egalitarian (E-) algorithms select the leximin-optimal assignment: they maximize the minimum utility \(\min_i U_{i,\omega(i)}\), then the second-lowest utility, and so on.
Between these, \ExactP{} maximizes the Kolm--Pollak equally distributed equivalent (EDE) \citep{pollak-1971, kolm-1976} instead of total utility.
For an inequality aversion parameter \(\kappa>0\), the EDE of utilities \(u_1,\dots,u_n\) is
\[
\mathrm{EDE}_\kappa(u)=-\frac{1}{\kappa}\ln\Bigl(\frac{1}{n}\sum_{i=1}^n e^{-\kappa u_i}\Bigr).
\]
\ExactP{} replaces each utility \(U_{ij}\) in the utility matrix with \(f(U_{ij})\), where
\[
f(u)=\frac{1-e^{-\kappa u}}{1-e^{-\kappa}},
\]
and then runs \Exact{} on the transformed utility matrix.\footnote{For numerical stability the solver uses equivalent utilities \(-e^{\kappa(c-U_{ij})}\), where \(c=\min_i\max_j U_{ij}\); this is a positive affine transformation of \(f\) and selects the same slate and assignment, but avoids the near-constant values of \(f\) at large \(\kappa\).}
The total transformed utility \(\sum_i f(U_{i,\omega(i)})\) is a strictly increasing function of the Kolm--Pollak EDE of the original utilities, so the two objectives select the same slate and assignment.
The parameter \(\kappa\) interpolates between utilitarian social welfare (total utility) as \(\kappa\to0\) and egalitarian social welfare (minimum utility) as \(\kappa\to\infty\).

\paragraph{Constituency size constraint}
Under the CC rule \citep{chamberlin-courant}, each voter is assigned to their favorite winner, and constituencies may have any size.
The Monroe rule \citep{monroe-1995} instead assigns each winner an equal-sized constituency of either \(\lfloor n/k\rfloor\) or \(\lceil n/k\rceil\) voters, as in the pipeline of \citet{fish-v2}.

\paragraph{Solution method}
\textsc{Exact} algorithms optimize the objective exactly by solving an integer program (\Cref{app:exact-lp-formulations}).
This is an NP-hard problem for both the CC and Monroe rules \citep{lu-boutilier-2011, procaccia-2008}.
\textsc{Greedy} algorithms select one candidate at a time over \(k\) rounds.
\textsc{Greedy} algorithms proceed differently depending on the constituency size constraint.
In \Greedy, each round selects the candidate and assignment that maximizes the objective function.
All voters are always assigned after round 1.
In \textsc{Monroe-Greedy} algorithms, only \(\lceil n/k\rceil\) voters are assigned in each round.\footnotemark{}
Only the voters not yet assigned score candidates.
A candidate's objective function is computed only over the \(\lceil n/k\rceil\) unassigned voters with the highest utility for it.\footnotemark[\value{footnote}]\footnotetext{(\(\lfloor n/k\rfloor\) in the last rounds if \(k \nmid n\))}
Upon selecting a winner, those voters are permanently assigned to that winner.

\LP{} approximates \Exact{} with a linear program: it uses the same problem formulation for slate selection and voter assignment as \Exact{},
but relaxes binary constraints to the interval \([0,1]\).
After solving the relaxed program, it selects the \(k\) candidates with the largest fractional values and assigns each voter to their favorite selected candidate.

\begin{table}[!t]
\centering
\footnotesize
\begin{tabular*}{\columnwidth}{@{\hspace{4pt}}l@{\extracolsep{\fill}\hspace{8pt}}c@{\extracolsep{0pt}\hspace{12pt}}c@{\hspace{4pt}}}
 & \multicolumn{2}{@{\hspace{8pt}}c@{\hspace{4pt}}}{\textit{Worst-case time}} \\
\textit{Algorithm} & \textit{Exp.} & \textit{Poly.} \\
\hline
\Exact{} & \(n,m\)\textsuperscript{a,b} & -- \\
\Greedy{} & -- & \(n,m,k\) \\
\LP{} & \(n,m\)\textsuperscript{c} & -- \\
\ExactMonroe{} & \(n,m\)\textsuperscript{a,b} & -- \\
\ExactP{} & \(n,m\)\textsuperscript{a,b} & -- \\
\ECCExact{} & \(n,m\)\textsuperscript{a,b,d} & -- \\
\EExactMonroe{} & \(n,m\)\textsuperscript{a,b,d} & -- \\
\UGreedyMonroe{} & -- & \(n,m,k\) \\
\GreedyMonroe{} & -- & \(n,m,k\) \\
\BaselineEMonroeReassign{} & \(n,k\)\textsuperscript{a,e} & \(m\) \\
\BaselineCCReassign{} & -- & \(n,m,k\) \\
\multicolumn{3}{@{\hspace{4pt}}p{\dimexpr\columnwidth-8pt\relax}@{\hspace{4pt}}}{%
\raggedright\rule{0pt}{2.5ex}\textsuperscript{a}Solver-dependent: the implementation solves integer programs by branch-and-bound (\Cref{app:brute-force-vs-exact}).\par
\textsuperscript{b}Enumerating all \(\binom{m}{k}\le 2^m\) slates instead and computing each slate's assignment directly is exponential only in \(m\), and polynomial in \(n\) and \(k\) (for Monroe assignments, \citealp{betzler-2013}; \Cref{app:baseline-reassign-complexity}).\par
\textsuperscript{c}Solver-dependent.
The simplex method we use has an exponential worst case; an interior-point method makes \LP{} polynomial in \(n\) and \(m\).
See \Cref{app:lp-complexity}.\par
\textsuperscript{d}Solves a sequence of integer programs, polynomially many in \(n\) (\Cref{app:exact-lp-formulations}).\par
\textsuperscript{e}The integer programs range over the baseline's slate only; \(m\) enters only through the baseline's slate selection.
With the slate fixed, the reassignment is polynomial in \(n\), \(m\), and \(k\) (\Cref{app:baseline-reassign-complexity}).}
\end{tabular*}
\caption{Worst-case time complexity of the voting algorithms as implemented, where \(k\) is the slate size, \(m\) the number of candidates, and \(n\) the number of voters.
Each row represents a complexity of \(O(2^{f}\cdot g)\), where \(f\) is a polynomial in the variables in the \textit{Exp.}\ (exponential) column, and \(g\) is a polynomial in the variables in the \textit{Exp.}\ and \textit{Poly.}\ (polynomial) columns.
These are upper bounds for our implementations (see \Cref{app:brute-force-vs-exact}), not for the underlying problems.}
\label{tab:time-complexity}
\end{table}

\paragraph{\Baseline{} \citep{fish-v2}}
The baseline pipeline selects its slate with the same voting algorithm as \GreedyMonroe{}, but interleaves selection with statement generation.
In each of the \(k\) rounds, \(m/k\) new candidates are generated from the opinions of the unassigned voters and added to the candidate pool, and the unassigned voters score them.
One candidate is selected, its voters assigned, and the round ends.
This uses \(\frac{1}{2} n (m + m/k)\) discriminative queries, the fewest of any algorithm we test (\Cref{tab:llm-call-comparison}).
If the slate contains one winner generated during each round, then no post-hoc improvements such as reassignment are possible without additional discriminative queries.
This is because the winner generated in the final round is never scored by the \(n-n/k\) already assigned voters.
Since no other voter can be assigned to the final winner, it must retain all of its currently assigned voters.
This constraint propagates backwards through each round.

\paragraph{\BaselineEMonroeReassign{}}
In some use cases, discriminative queries may be expensive, and it may be desirable to incur a performance cost to avoid computing a full utility matrix.
Still, better SWF performance than that of \Baseline{} can be attained with relatively few additional queries.
This algorithm selects the slate using \Baseline.
Then, full discriminative queries are performed on the slate.
Finally, voters are reassigned with \EExactMonroe{}.
This algorithm uses at most \(\frac{1}{2} n (m + m/k + k - 1)\) total discriminative queries.

\paragraph{\BaselineCCReassign{}}
Similar to \BaselineEMonroeReassign{}, but the Monroe constituency size constraint is removed and each voter is assigned to their favorite slate member.

\subsection{Results}
\label{sec:voting-results}

\begin{figure*}[t]
\centering
  \includegraphics[width=\textwidth]{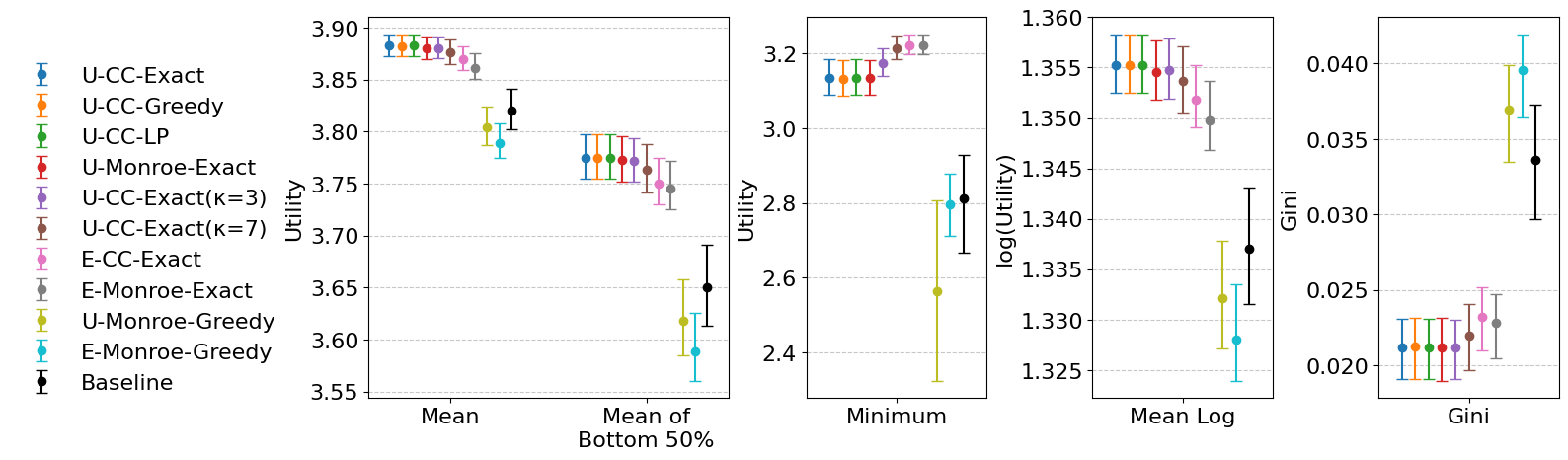}
  \caption{Mean voting algorithm SWF performance for \(k=5\) across the 10 utility matrices from \Cref{fig:swf-main} generated with GenerativeCC.
  The \Baseline{} series is generated from the pipeline of \citet{fish-v2} and is included for reference only. 
  Its results are not directly comparable as other pipeline elements besides the voting algorithm differ.}
  \label{fig:sfws-voting-algs}
\end{figure*}

\begin{figure}[t]
  \centering
  \includegraphics[width=\columnwidth]{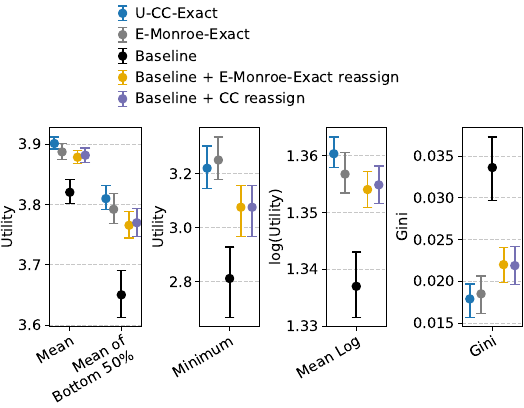}
  \caption{Mean voting algorithm SWF performance for \(k=5\) across the 15 partial utility matrices from \Cref{fig:swf-main}. The matrices are augmented with discriminative queries as described for \BaselineEMonroeReassign{} in \Cref{sec:algorithms}. Adding the corresponding reassignment step to \Baseline{} recovers 60--87\% of \Baseline's performance gap to \Exact{} and \EExactMonroe{}. This requires at most 67\% of the \(nm\) discriminative queries of a full utility matrix.}
  \label{fig:sfws-voting-algs-fish}
\end{figure}

We evaluate each voting algorithm on the social welfare functions from \Cref{sec:metrics}.
Using the 10 GenerativeCC utility matrices from \Cref{fig:swf-main}, we produce the results in Figure~\ref{fig:sfws-voting-algs}.
Using the 15 baseline utility matrices from \Cref{fig:swf-main}, we produce the results in Figure~\ref{fig:sfws-voting-algs-fish}.

The algorithms form three clusters based on their performance.
Cluster 1: \textsc{CC} and \textsc{Exact} algorithms perform relatively well on every SWF.
Cluster 2: \textsc{Monroe-Greedy} algorithms and \Baseline{} perform much worse on every SWF.
Cluster 3: \BaselineReassign{} algorithms in \Cref{fig:sfws-voting-algs-fish} fall in between.
All differences quoted below are in utility on the 0--4 Likert scale, as means over utility matrices.

\paragraph{The partial utility matrix is \Baseline's main limiting factor}
The \BaselineReassign{} algorithms leverage their additional discriminative queries to recover most of the SWF performance gap among \textsc{E-Monroe} algorithms.
\BaselineEMonroeReassign{} recovers 87\% of the gap between \Baseline{} and \EExactMonroe{} in mean utility, 81\% in bottom-50\% mean utility, and 60\% in minimum utility.
\BaselineCCReassign{} performs almost identically.
In our setting, this requires at most 11\% more queries than \Baseline, compared to the 67\% more required by \EExactMonroe{}.
This is the largest improvement from any single design choice we vary.
It exceeds the effects of the objective function, the constituency size constraint, and exact vs.\ greedy selection under CC.

\paragraph{Polynomial-time \textsc{CC} algorithms perform competitively}
\Greedy{} and \LP{} (polynomial with an interior-point solver, \Cref{app:lp-complexity}) perform nearly indistinguishably from \Exact{}.
\LP{} realizes identical voter utilities to \Exact{} on all 10 utility matrices, and \Greedy{} on 7 of the 10, with no mean SWF differing by more than 0.002.

\paragraph{\textsc{Monroe-Greedy} algorithms perform poorly}
Some aspect of \textsc{Monroe-Greedy} algorithms severely and uniquely limits their performance relative to the others tested.
We are uncertain as to its exact nature.
One possible cause is the absence of global optimization steps.
\textsc{CC-Greedy} algorithms perform multiple optimizations over all voters, reassigning every voter to their favorite slate member after each round.
However, \textsc{Monroe-Greedy} algorithms permanently assign voters to their first candidate.

\paragraph{The constituency size constraint has little performance effect}
Three pairs of algorithms provide supporting evidence.
\ExactMonroe{} performs almost identically to \Exact{} in all SWFs.
There is a small but clear drop in performance from \ECCExact{} to \EExactMonroe{}.
The \BaselineReassign{} algorithms show a similar pattern.
Together, these indicate that \textbf{the Monroe constituency size constraint has only a small negative effect on representation for this dataset} for either objective function.
This effect is an order of magnitude smaller than the cost of greedy assignment under that constraint.

\paragraph{\ExactP{} provides a favorable Pareto front and flexibility}
\ExactP{} provides favorable SWF tradeoffs near either end of the egalitarian--utilitarian spectrum.
At \(\kappa=3\), minimum utility is noticeably boosted compared to \Exact{} at a very small cost to other SWFs.
At \(\kappa=7\), minimum utility nearly matches that of \ECCExact{}, with significantly better performance on all other SWFs.
A utilitarian objective with a strong transformation offers more flexibility than the egalitarian objective: \(\kappa\) can be tuned to buy back much of the welfare that the egalitarian objective gives up, at little cost to the worst-off voter.

The voting algorithms fall into two categories: those that scale poorly but offer strong optimality guarantees, and those that scale well but have no such guarantees.
We use \Exact{} in the main pipeline because it is feasible at the scale of the chatbot personalization dataset and performs well empirically.
When scaling GenerativeCC to elections with many more voters, \Greedy{} or \LP{} appear to be plausible substitutes.
A Kolm--Pollak transformation may also be attractive in providing probable (but not guaranteed) protection against highly unequal outcomes.

\section{Related Work}
\subsection{AI Systems for Virtual Democracy}
GenerativeCC builds directly on the work of \citet{fish-v2}.
Their system uses virtual voters to evaluate and generate candidate statements, then uses an approximation of the Monroe rule \citep{monroe-1995} to select a slate.
We relax the constituency size constraint, test a variety of voting algorithms, improve their LLM-based implementation, and use a suite of SWFs to measure performance.
\citet{gsc-next-gen} also extend the work of \citet{fish-v2}, building a similar LLM system, but focus on achieving theoretical guarantees using approximately optimal queries under constraints on statement length.
\citet{habermas-machine} build a generative virtual democracy system and study its performance with a large-scale human study.
While their system uses ranked ballots and selects a single winning statement for many small groups of up to 6 participants, ours uses range ballots and selects a weighted slate of winners to represent one group of 100 opinions.
\citet{polis} describe Polis, a digital democracy system that summarizes and analyzes the opinions of thousands of participants using iterative participant feedback on each other's statements.
GenerativeCC generates new statements and requires participant input only once, eliminating the bias in Polis related to varying levels and timing of participation.
\citet{bakker-consensus} build a generative social choice system using reward and statement generation models, each fine-tuned using data from over 3000 human participants.
GenerativeCC uses in-context learning \citep{xie-in-context-learning-2021} instead of fine-tuning, and uses a multiwinner election to represent opinions rather than a single-winner election to reach consensus.

\citet{newberry-moral-parliaments} --- and earlier, \citet{bostrom-moral-parliaments-2009} --- propose the parliamentary approach to moral uncertainty, an informal decision-making method for individuals which initially inspired this project.
In their approach, various ethical systems with weighted voting power are represented in a simulated parliament, where they bargain and vote on decisions.
GenerativeCC could be applied to select the members in an LLM-based implementation of such a parliament.
\citet{conitzer-2017-moral-ai} envision a similar system implemented using AI, where models of individuals' values vote to make moral decisions.
\citet{ouwerx-parliaments} partially implement a simple automated moral parliament, prompting LLM representatives to make compromises to their stances.

\subsection{Voting Systems}
\citet{chamberlin-courant} introduce a system for fully proportional representation in multiwinner elections, where each voter is assigned to one representative, each representative holds a weight proportional to their number of assigned voters, and winners are selected to maximize an objective function.
Our voting algorithms follow this design, but we use range ballots instead of their ranked ballots.
The optimal CC slate can be found by solving an integer program \citep{potthoff-brams-1998}, as in our \Exact{} algorithm.
However, this problem is NP-hard \citep{procaccia-2008, lu-boutilier-2011}, so polynomial-time approximations offer a practical alternative.
\citet{nemhauser-1978} and \citet{lu-boutilier-2011} bound the worst-case performance of greedy approximations.
Prior works such as \citet{ageev-sviridenko-2004} and \citet{calinescu-2007} find approximate solutions to the CC rule by solving an LP relaxation and applying pipage rounding to select winners.
Our \LP{} algorithm is similar except for the rounding method, which has precedent in participatory budgeting \citep{sreedurga-2022}.
\citet{skowron-2015} test a greedy Monroe rule approximation similar to our \BaselineEMonroeReassign{} and find that the reassignment step noticeably improves solution quality for ranked ballots.
This is consistent with our finding for range ballots on the \citet{fish-v2} dataset.

The Kolm--Pollak equally distributed equivalent (EDE) \citep{kolm-1976, pollak-1971} is a social welfare function containing a scalar parameter that interpolates between mean utility and minimum utility. We use it as an objective function, as \citet{horton-2025} do for the problem of facility location.

We do not evaluate other common multiwinner rules such as proportional approval voting, Phragm\'{e}n's sequential method \citep{janson_phragmens_2016}, and the method of equal shares \citep{peters_proportional_2022}, since they consider a voter's satisfaction with all winners rather than only with their assigned representative.

\section{Discussion}

\subsection{Limitations} \label{sec:limitations}

\paragraph{Limited scope of evaluation}
Our case study uses a single dataset.
While its realism is an advantage over synthetic opinion distributions, for example, those used by \citet{chandak-2023}, it remains unclear how well the observed gains generalize to other domains or other distributions of opinions.
Additionally, the small sample sizes (10 runs of GenerativeCC and 15 of the baseline) may underestimate the variance due to not sufficiently representing the population distribution of outputs for a fixed input set of opinions.

\paragraph{Virtual voters use weak LLMs}
Due to limited budget, we use GPT-4o mini for discriminative queries.
This likely introduces additional noise into the estimated utility matrix.
Although that should not systematically favor our method over the baseline, we do not perform the kind of direct human validation reported by \citet{fish-v2}.
It therefore remains possible that part of the observed improvement reflects the specifics of the models and data used here.
In general, we make no claims about the absolute alignment with human participants of the range ballots filled out by our LLM-based virtual voters.

\paragraph{Strategic voting}
Every reasonable single-winner voting system with at least three candidates incentivizes strategic voting \citep{gibbards-theorem}.
\citet{preference-overstating} show that in large single-winner elections, strategic voters treat range ballots as approval ballots, eliminating their expressivity advantage.
This likely extends to multiwinner elections.
Virtual voters could mitigate strategic voting, depending on how they are trained \citep{rangevoting-range-voting, newberry-moral-parliaments}.
Even if a virtual voter could be trained to report its principal's beliefs honestly, the principal is still incentivized to misrepresent her beliefs in the training data.
Ensuring virtual voter honesty is a difficult problem outside of our scope, and we simply assume that the participant opinions in the dataset that we test are honest.
Approval-style ballots may therefore remain attractive in real deployments.

\paragraph{Inherited limitations from prior work}
Like \citet{fish-v2}, we do not solve broader challenges of LLM-mediated democracy, including vulnerability to jailbreaks, manipulation, and potential bias against demographic groups.
These issues remain significant obstacles to real-world deployment.

\subsection{Future Work}

To address the limited scope of evaluation, future work should evaluate representative slate generation systems on additional datasets such as those of \citet{gsc-next-gen} and synthetic datasets.
Work is needed to develop better LLM-based virtual voters than our simple in-context learning methods.
Evaluations of a virtual voter's ability to represent the opinions of individual humans should also be developed.
Potential improvements to GenerativeCC itself include using more capable LLMs and Psi proportional representation voting algorithms \citep{rangevoting-optimal-pr}, and exploring the tradeoffs of approval ballots.
Insight can also be gained from human studies of representative slate generation systems.
For example, the experimental design of \citet{habermas-machine} could be adapted to use larger groups of participants, and a human validation study like that of \citet{fish-v2} could be repeated for new systems.

\section{Conclusion}

We studied the task of compressing many free-form opinions into a small, weighted slate of representative statements.
The goal was not to achieve consensus in a single step, but to concisely model diversity for potential downstream applications.

We presented GenerativeCC, an LLM-based pipeline that combines statement generation, virtual voting, and multiwinner range voting algorithms to select representative statements and assign voters.
On the chatbot personalization dataset, this pipeline improves on the closest prior system across all selected social welfare functions.
Ablation results suggest that the improvement is mostly due to evaluating more voters against more candidates and optimizing assignment globally.

While this work remains exploratory and is limited to a single dataset, we see representative slate generation as a useful subproblem for virtual democracy, and GenerativeCC as a starting point for focused development.

\bibliography{gen_social_choice}

\appendix
\crefalias{section}{appendix}
\crefalias{subsection}{appendix}
\crefalias{subsubsection}{appendix}

\section{Author Contributions}

AS produced the initial idea for the project, and both authors refined it.
AS performed the literature review and contextualized the project, as well as the selection, design, and testing of the axioms (\Cref{app:axioms}), and implemented some voting algorithms.
PB developed and implemented the \textsc{U-CC} voting algorithms, did initial design of some axioms, implemented the LLM embeddings, added formal proofs, and ran the similarity measure and statement count ablation studies.
Both authors performed main pipeline experiments, analysis, time complexity analysis, and both wrote the paper.

\section{Similarity Measure Ablation Study Details}
\label{app:embedding-ablation-details}

\begin{figure}[t]
  \begin{center}
  \includegraphics[width=\columnwidth]{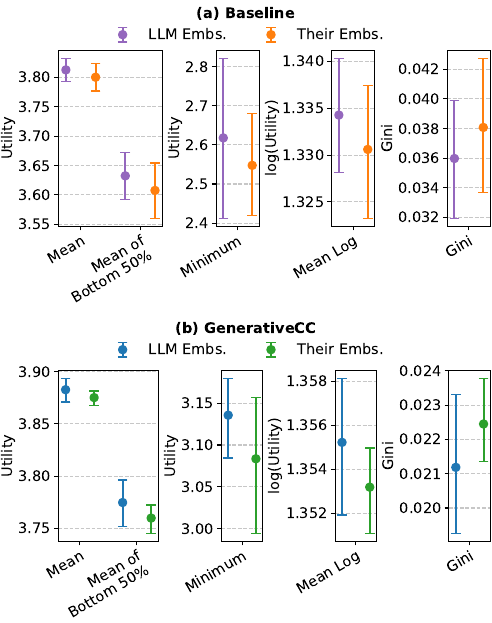}
  \caption{Comparison of SWF performance for an ablation changing only the opinion similarity measure in (a) the \citet{fish-v2} baseline and (b) GenerativeCC. Using the LLM embedding similarity measure accounts for only a small portion of the overall SWF performance difference in \Cref{fig:swf-main}.
}
  \label{fig:scalar-metrics-embeddings}
  \end{center}
\end{figure}

\begin{figure*}[t]
  \begin{center}
  \includegraphics[width=0.8\textwidth]{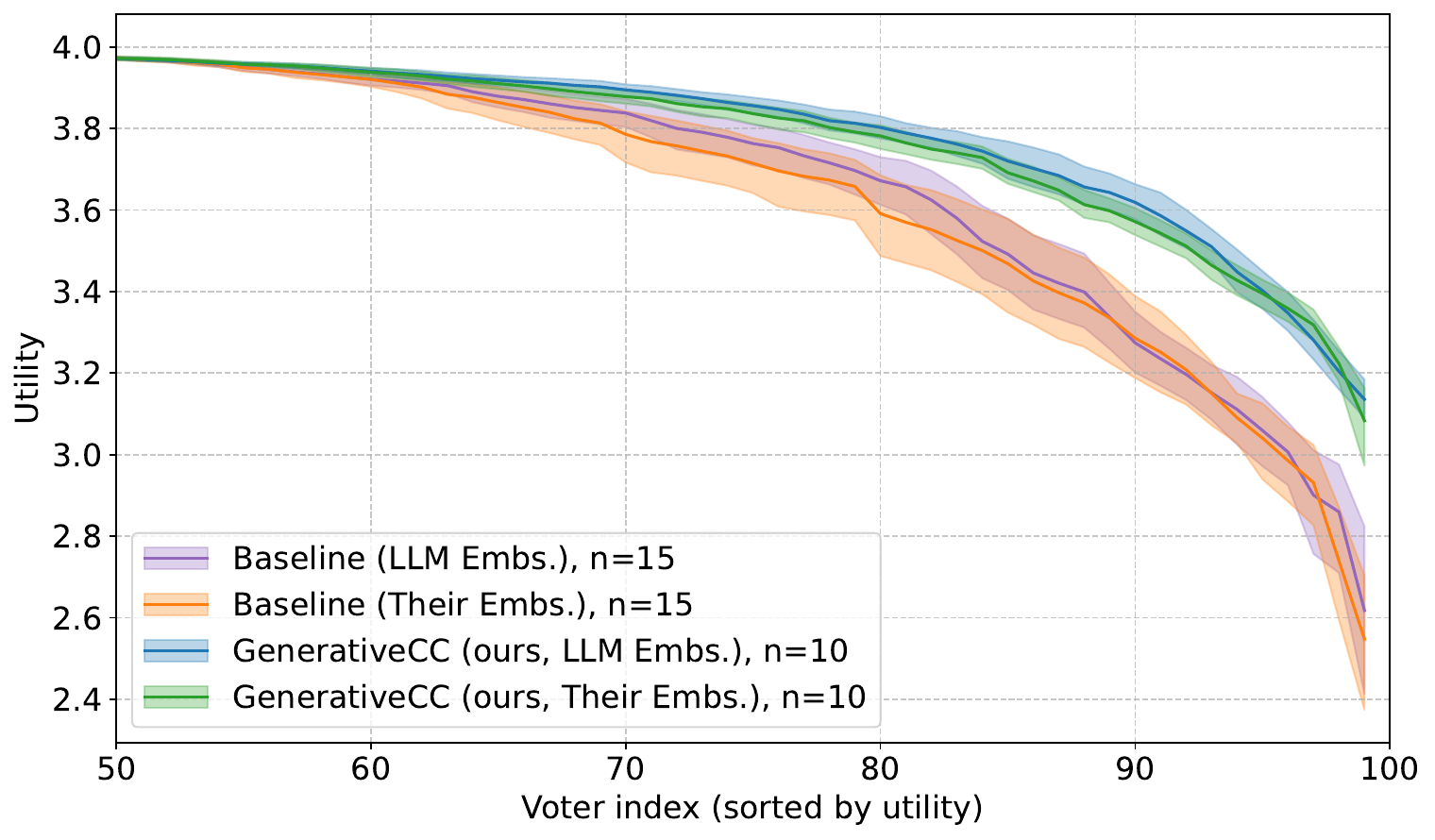}
  \caption{While the LLM embedding similarity measure improves utilities fairly consistently, the effect remains limited at the individual voter level.
  Lines are the mean sorted vectors of voter utilities, and bands their 95\% confidence intervals.}
  \label{fig:mth-happiest-embeddings}
  \end{center}
\end{figure*}

\Cref{fig:scalar-metrics-embeddings,fig:mth-happiest-embeddings} show the results of running GenerativeCC and the pipeline of \citet{fish-v2} with two opinion similarity measures on the chatbot personalization dataset: similarity of the LLM embeddings of opinion summaries (\Cref{sec:statement-generation}), and the similarity measure of the baseline, which uses discriminative queries (\Cref{sec:inference-costs}).
In both pipelines, the similarity measure only determines the groups of similar voters that a subset of the statement generators are prompted with: the five clusters in GenerativeCC (\Cref{sec:statement-generation}), and the nearest neighbors found by three of the six generators of the baseline.
Switching to the LLM embedding similarity measure accounts for only a small portion of the overall difference in performance.

Both baseline series in this ablation use a slightly modified \citet{fish-v2} pipeline with a different voting algorithm due to a mistake in the experiment.
Each round of slate selection considers only the candidates generated in that round, rather than all previously generated candidates.
We expect this change to an unrelated part of the pipeline to introduce negligible bias in the comparison, so we did not rerun the experiment.

\section{Statement Count Ablation Study Details}
\label{app:statement-ablation-details}

Because GenerativeCC generates more candidate statements than the baseline (42 vs.\ 30 in the chatbot personalization experiments), we ran an additional ablation to test whether this difference alone explains the performance gap.

In the ablated variant, we subsample the output of the generator that proposes five statements at once.
For each such query, we retain only 3 randomly selected statements and discard the remaining 2.
Since this generator is applied once to the full population and once to each of the five clusters, the total number of candidates is reduced by \(6\times 2=12\), bringing the total from 42 down to 30.

\begin{figure*}[t]
  \begin{center}
  \includegraphics[width=0.8\textwidth]{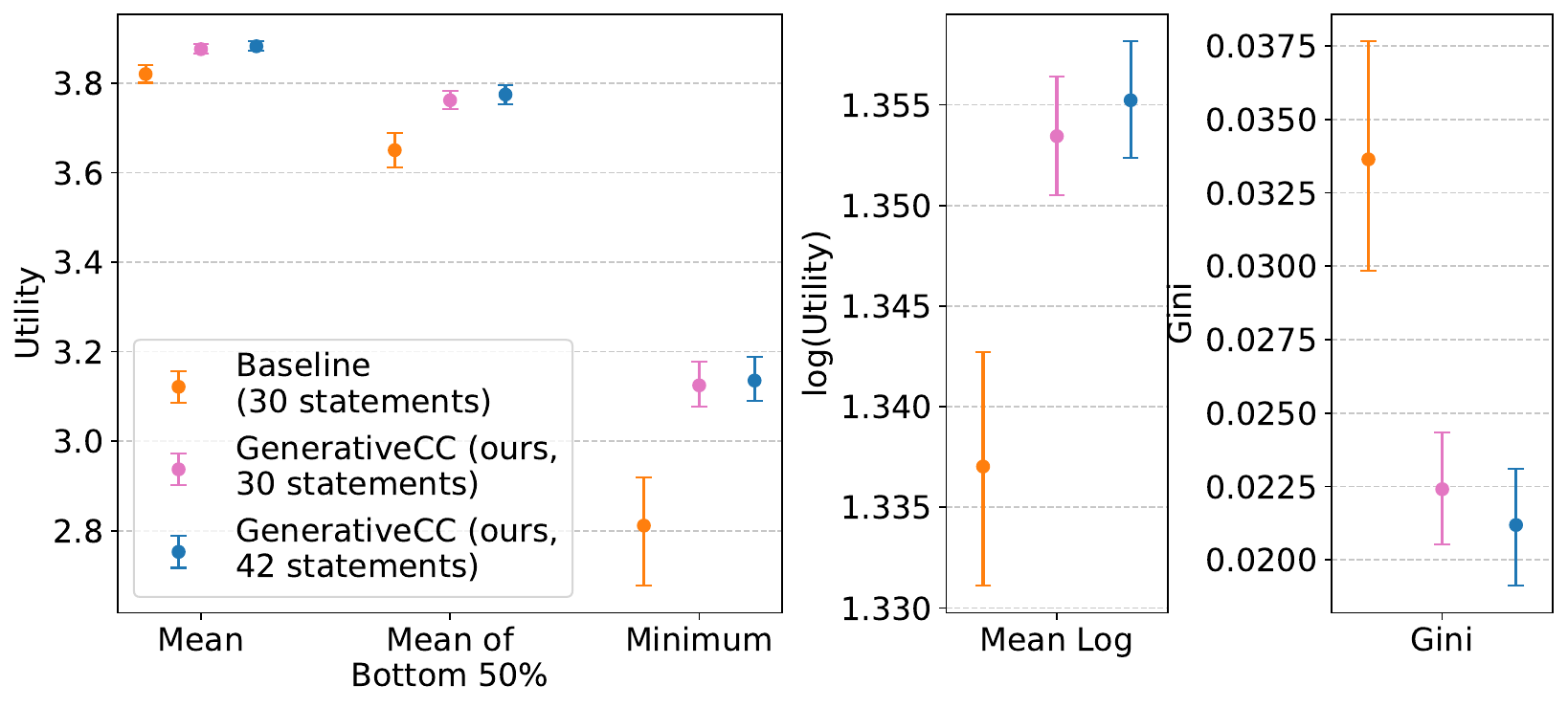}
  \caption{Reducing GenerativeCC to the same number of generated statements as the baseline has little effect on performance.}
  \label{fig:statement-ablation-comparison}
  \end{center}
\end{figure*}

\Cref{fig:statement-ablation-comparison} compares the full GenerativeCC pipeline, the ablated pipeline, and the baseline of \citet{fish-v2}.
The ablation causes little change in performance, and the gap to the baseline remains nearly unchanged across SWFs.
This supports the claim that our gains are not primarily due to a larger candidate pool.

\section{Voting Algorithm Details}

\subsection{Optimization Problems of the \textsc{Exact} Algorithms and \LP{}}
\label{app:exact-lp-formulations}

We solve all integer programs with PuLP/CBC \citep{pulp, john_forrest_cbc}.
At the scale of the chatbot personalization dataset, the solver terminates quickly, but exact worst-case complexity remains exponential.

Both \Exact{} and \LP{} are based on the same assignment-and-selection optimization problem.
Let \(x_j\) indicate whether candidate \(j\) is selected, and let \(y_{ij}\) indicate whether voter \(i\) is assigned to candidate \(j\).
\Exact{} solves
\[
\begin{aligned}
\text{maximize} \quad & \sum_i \sum_j U_{ij}\cdot y_{ij} \\
\text{subject to} \quad
& \sum_j x_j = k \\
& \sum_j y_{ij} = 1 \quad \forall i \\
& y_{ij} \le x_j \quad \forall i,j \\
& x_j \in \{0,1\} \quad \forall j \\
& y_{ij} \in \{0,1\} \quad \forall i,j.
\end{aligned}
\]

\LP{} uses the same objective and constraints, but relaxes the integrality conditions to
\[
x_j \in [0,1] \quad \forall j,
\qquad
y_{ij} \in [0,1] \quad \forall i,j.
\]

After solving the LP relaxation, we select the \(k\) candidates with highest fractional \(x_j\) values and assign each voter to their favorite selected candidate.

\ExactMonroe{} adds the constituency size constraints
\[
\lfloor n/k\rfloor\, x_j \;\le\; \sum_i y_{ij} \;\le\; \lceil n/k\rceil\, x_j \quad \forall j
\]
to the integer program of \Exact{}.
Each selected candidate is therefore assigned \(\lfloor n/k\rfloor\) or \(\lceil n/k\rceil\) voters, and each unselected candidate none.

The egalitarian algorithms \ECCExact{} and \EExactMonroe{} solve a sequence of integer programs with the constraints of \Exact{} and \ExactMonroe{}, respectively.
The first maximizes an auxiliary variable \(z\) subject to the additional constraints
\[
z \;\le\; \sum_j U_{ij}\, y_{ij} \quad \forall i,
\]
so its optimal value \(z^\star\) is the largest achievable minimum utility.

The remaining programs break ties leximin.
For an assignment, let \(B(t)=\sum_{i,j:\,U_{ij}\le t} y_{ij}\) be the number of voters with utility at most \(t\), and \(B^<(t)\) the number with utility below \(t\); both are linear in \(y\).
One sorted utility vector is leximin-better than another exactly when its \(B\) is smaller at the lowest threshold where the two differ.
The levels \(t_1<t_2<\cdots\) of the leximin-optimal solution are therefore found in turn.
Let \(c_0=0\), and let \(c_{l-1}\) be the number of voters at or below the levels found so far.
The next level \(t_l\) is the largest achievable \((c_{l-1}+1)\)-th lowest utility, which an integer program maximizes as \(z\) subject to \(z\le\sum_j U_{ij}y_{ij}+M w_i\) for all \(i\), with binary \(w_i\), \(\sum_i w_i\le c_{l-1}\), and \(M=\max U-\min U\).
For \(l=1\) this is the program above.
Then \(c_l\) is the smallest achievable \(B(t_l)\), which needs a second integer program only if the solution found has more than \(c_{l-1}+1\) voters at or below \(t_l\).
Every later program adds the constraints \(B^<(t_l)\le c_{l-1}\) and \(B(t_l)\le c_l\), which every leximin-optimal solution satisfies.
Each \(t_l\) is read from the utilities of the solution, rather than from the solver's objective value, to avoid losing ties to floating point error.

After each level, a feasibility program checks whether a different slate also satisfies these constraints.
If none does, the slate is leximin-optimal.
For \ECCExact{}, the search then stops, since assigning each voter to their favorite slate member is leximin-optimal for a fixed slate.
For \EExactMonroe{}, the remaining levels determine only the assignment, so the search continues with the candidates restricted to the slate.
It stops once every voter is at or below some level (\(c_l=n\)).

\subsection{Time Complexity of \Exact{}} \label{app:brute-force-vs-exact}
The \Exact{} algorithm solves the integer program of \Cref{app:exact-lp-formulations}.
Its complexity follows from three stages: formulating the program, solving it, and extracting the assignment from the solution.

\paragraph{Problem size} The formulation has $m$ selection variables $x_j$ and $nm$ assignment variables $y_{ij}$, for $nm+m$ binary variables in total.
The constraints are one slate-size constraint, $n$ assignment constraints (one per voter), and $nm$ coupling constraints $y_{ij}\le x_j$, for $nm+n+1$ constraints in total.
Writing out the objective and these constraints therefore takes $O(nm)$ time, and reading the $O(nm)$ variable values back out to recover the slate and assignment is likewise $O(nm)$.

\paragraph{Solving} The solve step dominates.
We bound the time complexity of branch-and-bound with a simplex method that does not cycle, the methods CBC is built on.
CBC adds further techniques, such as presolve, cutting planes, and primal heuristics, which we do not analyze; this is one reason \Cref{tab:time-complexity} marks these bounds as solver-dependent.
Each branching step fixes one more binary variable, so the search tree has at most \(2^{nm+m+1}\) nodes.
Each node solves a linear relaxation.
The simplex method visits each basis at most once, and the number of bases is at most \(2^{V+C}\) for \(V\) variables and \(C\) constraints, with polynomial work per pivot.

The same argument applies to the other algorithms that solve integer programs.
\ExactP{} first transforms the \(nm\) utilities, which takes \(O(nm)\) time.
\ExactMonroe{} adds \(2m\) constituency size constraints.
\ECCExact{} and \EExactMonroe{} solve at most \(3n+1\) integer programs (\Cref{app:exact-lp-formulations}), each with at most \(nm+m+n\) binary variables and a number of constraints polynomial in \(n\) and \(m\).

\paragraph{Comparison with brute force} An alternative exact baseline is to enumerate all \(\binom{m}{k}\) possible slates and compute the optimal assignment for each slate directly.
That brute-force procedure has complexity
\[
O\!\left(k n \binom{m}{k}\right).
\]
Since \(\binom{m}{k}\le m^k/k!\) and \(\binom{m}{k}\le 2^m\), it is exponential only in \(m\), and polynomial in \(n\) and \(k\).
We do not treat this as the worst-case complexity of the IP-based implementation.
Rather, it is a useful comparison point: both approaches are exact, but they expose different computational bottlenecks.
In practice, the IP solver's better average-case performance makes it far faster than exhaustive enumeration on the chatbot personalization dataset.

\subsection{Time Complexity of \LP{}}
\label{app:lp-complexity}
\LP{} uses the same formulation as \Exact{}, with the integrality constraints relaxed to $[0,1]$, so it has the same $O(nm)$ variables and $O(nm)$ constraints.
Its worst-case complexity depends entirely on which linear-programming method the solver applies.

\paragraph{Simplex (as run)} Our experiments use PuLP/CBC, which solves the relaxation with the simplex method.
Simplex runs in polynomial time on virtually every practical instance, but no polynomial worst-case bound is known for it: adversarial constructions (e.g.\ Klee--Minty cubes) force common pivot rules to visit a number of vertices exponential in the problem size.
Its time complexity is bounded by the number of bases, as in \Cref{app:brute-force-vs-exact}, so it is exponential in \(n\) and \(m\), as reported in \Cref{tab:time-complexity}.
Selecting the \(k\) largest fractional values and assigning each voter to their favorite selected candidate is polynomial in \(n\) and \(m\), since \(k\le m\).
As we run it, \LP{} therefore shares the same exponential worst case as \Exact{}, even though it is fast in practice.

\paragraph{Interior-point (polynomial alternative)} This exponential worst case is not inherent to the LP and can be removed by switching to an interior-point method, which runs in time polynomial in the size of the program, and therefore polynomial in \(n\) and \(m\) for utilities given to fixed precision, as ours are.
This requires only a change of solver, for example
\begin{verbatim}
# instead of the default simplex solver:
prob.solve(pulp.PULP_CBC_CMD(msg=0))

# use an interior-point solver:
prob.solve(
    pulp.GLPK_CMD(
        options=['--interior']))
# or a solver with a built-in
# interior-point method, e.g. CPLEX:
prob.solve(pulp.CPLEX_CMD())
\end{verbatim}
We decided against using this solver in our experiments because it substantially increased the runtime, even beyond that of the exact IP solver.
It seems likely that commercial solvers lead to faster runtime.

Thus, while the \LP{} variant we evaluate has a worst-case time complexity exponential in \(n\) and \(m\), an interior-point deployment is polynomial in \(n\) and \(m\) at no change to the formulation.

\subsection{Time Complexity of \BaselineEMonroeReassign{}}
\label{app:baseline-reassign-complexity}
The reassignment step runs \EExactMonroe{} on the utility matrix restricted to the baseline's slate, so it solves the integer programs of \Cref{app:exact-lp-formulations} with the slate fixed and $nk$ assignment variables.
Solved by branch-and-bound, as in our implementation, its worst-case time complexity is exponential in \(n\) and \(k\) and does not depend on \(m\), by the argument of \Cref{app:brute-force-vs-exact} with the \(k\) slate members in place of the \(m\) candidates.
Selecting the slate with \Baseline{} takes time polynomial in \(n\), \(m\), and \(k\), so the whole algorithm is exponential in \(n\) and \(k\) and polynomial in \(m\).
Because the slate is fixed, the reassignment can also be computed in polynomial time, as a minimum-cost flow.
In the flow network, each voter sends one unit of flow to a slate member, and each slate member receives between $\lfloor n/k\rfloor$ and $\lceil n/k\rceil$ units.
Let $v_1<\cdots<v_L$ be the distinct utilities on the slate, with $L\le nk$.
Assigning voter $i$ to slate member $j$ costs $\sum_{l:\,v_l\ge U_{ij}}(n+1)^{L-l}$, so the total cost of an assignment is $\sum_l (n+1)^{L-l} B(v_l)$, with $B$ as in \Cref{app:exact-lp-formulations}.
Since each $B(v_l)\le n$, minimizing this cost minimizes $B(v_1),B(v_2),\dots$ lexicographically, which is exactly the leximin criterion.
The costs have $O(nk\log n)$ bits, so a minimum-cost flow algorithm runs in time polynomial in $n$ and $k$, and the whole algorithm, including the slate selection, is polynomial in \(n\), \(m\), and \(k\).
The same construction computes the leximin assignment for any fixed slate, so enumerating all \(\binom{m}{k}\le 2^m\) slates gives an implementation of \EExactMonroe{} that is exponential only in \(m\), and polynomial in \(n\) and \(k\).

\section{Social Choice Axioms}
\label{app:axioms}

This appendix defines the social choice axioms we consider (\Cref{app:axiom-definitions}), reports which \textsc{U-CC} voting algorithms satisfy them (\Cref{app:axiom-results}), proves the satisfied axioms and the implications among them (\Cref{app:axiom-proofs}), gives counterexamples for the failures (\Cref{app:voting-failures}), and discusses the limitations of the axioms (\Cref{app:axiom-discussion}).

\subsection{Definitions}
\label{app:axiom-definitions}

In addition to the social welfare functions of \Cref{sec:metrics}, we evaluate the \textsc{U-CC} voting algorithms of \Cref{sec:algorithms} against a set of social choice axioms.
The axioms are criteria expressed in terms of the algorithm's selected voter assignment $\omega$, and some alternative voter assignment $\omega'$ that was not selected.
To satisfy an axiom, the criteria must hold for all possible utility matrices $U$ and all possible $\omega'$ for each matrix, except for cases where the utilities for multiple slates or candidates have identical sums; we call this exclusion the \emph{no-ties condition}.
Since the discriminative query returns floating-point-valued utilities, and all of the voting algorithms under study are additive, such ties are exceedingly rare in practice.
We consider an axiom to have failed only if a counterexample utility matrix that satisfies the no-ties condition can be specified.
Write $u_\omega=(U_{1,\omega(1)},\ldots,U_{n,\omega(n)})$ for the utility vector realized by an assignment $\omega$, and let $u_{\omega,(1)}\le\cdots\le u_{\omega,(n)}$ denote its ascending sort.

\paragraph{Symmetry}
Changing the order of voters or statements in the utility matrix $U$ does not change $\omega$.

\paragraph{Independence of Common Scale}
Linearly scaling all utilities by a positive constant never changes $\omega$.

\paragraph{Monotonicity}
Increasing (decreasing) a voter's score for a winning (losing) candidate never causes that candidate to lose (win).

\paragraph{Individual Pareto Efficiency}
No $\omega'$ \emph{Pareto-dominates} $\omega$, meaning no $\omega'$ increases total utility without decreasing any individual voter's utility.
Formally, $U_{i,\omega'(i)}\ge U_{i,\omega(i)}$ for all $i$ with at least one strict inequality.

\paragraph{Sorted Pareto Efficiency \citep{sorted-pareto}}
No $\omega'$ \emph{sorted-Pareto-dominates} $\omega$, meaning no $\omega'$ has a sorted utility vector that Pareto-dominates that of $\omega$.
Formally, $u_{\omega',(\ell)}\ge u_{\omega,(\ell)}$ for all $\ell$ with at least one strict inequality.
Sorted Pareto Efficiency implies Individual Pareto Efficiency (see \Cref{app:axiom-implications} for proof).

\paragraph{Generalized Lorenz Efficiency \citep{shorrocks-1983}}
No $\omega'$ \emph{generalized-Lorenz-dominates} $\omega$, meaning no $\omega'$ has a generalized Lorenz curve that dominates that of $\omega$.
Formally, writing $\mathrm{GL}_r(\omega)=\sum_{\ell=1}^{r}u_{\omega,(\ell)}$ for the ordinates of the generalized Lorenz curve of $\omega$, $\mathrm{GL}_r(\omega')\ge\mathrm{GL}_r(\omega)$ for all $r=1,\ldots,n$ with at least one strict inequality.
Equivalently, when all voters are anonymized, it is impossible to select an $\omega'$ such that the anonymous transformation of $u_{\omega}$ to $u_{\omega'}$ can be expressed as a non-empty series of actions either granting positive utility to a voter or transferring utility from ``wealthier'' voters to ``poorer'' voters without reversing their order \citep[Thm.~1]{kostreva-ogryczak-wierzbicki-2004}.
Generalized Lorenz Efficiency implies Sorted Pareto Efficiency (see \Cref{app:axiom-implications} for proof).

\paragraph{Egalitarian--Utilitarian Efficiency}
No $\omega'$ has both greater total and minimum utility.

\paragraph{Non-radical Utilitarianism}
No $\omega'$ has marginally lower total utility and substantially higher minimum utility.
More formally, with the selected assignment $\omega$ having total utility $u_{\mathrm{tot}}$ and minimum utility $u_{\mathrm{min}}$, there exists no $\omega'$ with total utility $u_{\mathrm{tot}} - \delta$ and minimum utility $u_{\mathrm{min}} + \epsilon$, where $\epsilon > 0, \delta > 0$ and $\epsilon/\delta$ is arbitrarily large.

We do not aim to satisfy committee monotonicity \citep{elkind-committee-monotonicity} or balanced justified representation \citep{fish-v2}.
\Cref{tab:committee-monotonicity-example,tab:bjr-example} illustrate why these properties may be undesirable for representative slate generation.

\begin{table}[t]
\centering
\begin{tabular}{l|ccc}
\hline
 & $a_1$ & $a_2$ & $a_3$ \\
\hline
Voter 1 & 2 & 3 & 0 \\
Voter 2 & 2 & 0 & 3 \\
\hline
\end{tabular}
\caption{Example utility matrix where violating committee monotonicity is desirable when increasing the slate size from \(k=1\) to \(k=2\).}
\label{tab:committee-monotonicity-example}
\end{table}

\begin{table}[t]
\centering
\begin{tabular}{l|cc}
\hline
 & $a_1$ & $a_2$ \\
\hline
Voter 1 & 1 & 0 \\
Voter 2 & 1 & 0 \\
Voter 3 & 1 & 0 \\
Voter 4 & 0 & 1 \\
\hline
\end{tabular}
\caption{Example utility matrix with \(k=2\) where enforcing BJR reduces utility for one of voters 1, 2, and 3.
Under BJR, \(a_1\) and \(a_2\) must have equal numbers of voters assigned.}
\label{tab:bjr-example}
\end{table}

\subsection{Results}
\label{app:axiom-results}

We evaluate voting algorithms against each axiom using a set of adversarial utility matrices.
These matrices are generated both manually and using LLMs (ChatGPT 5.3 and Claude Opus 4.7).
For \Exact{}, we provide formal proofs of satisfaction of some axioms in \Cref{app:exact-axiom-proofs}.
As we do not provide formal proofs of satisfaction for other voting algorithms, false positives remain possible, but any hypothetical false positives would not affect our conclusions.
Results are shown in \Cref{tab:voting-axioms}.
Counterexamples for key axiom failures are provided in \Cref{app:voting-failures}.

\begin{table*}[t]
\centering
\small
\begin{tabular}{@{\hspace{4pt}}l*{4}{@{\hspace{8pt}}c}@{\hspace{4pt}}}
\hline
 & \Exact{} & \ExactP{} & \Greedy{} & \LP{} \\
\hline
Independence of Common Scale
& \Pass
& \Fail\tablefootnote{The Kolm--Pollak EDE is invariant to a common additive shift of utilities rather than to a common scaling \citep{blackorby-donaldson-1980}; see \Cref{app:exactp-ics}.}
& \Pass
& \Pass \\

Symmetry
& \Pass
& \Pass
& \Pass
& \Fail\tablefootnote{See \Cref{app:lp-worst}.} \\

Monotonicity
& \Pass
& \Pass
& \Pass
& \Fail\tablefootnote{See \Cref{app:lp-worst}.} \\

Individual Pareto Efficiency
& \Pass
& \Pass
& \Fail\tablefootnote{Shown by \citet{lackner-skowron-2020} Example 4 for approval ballots, a special case of range ballots for which \Greedy{} is equivalent to sequential Chamberlin--Courant. See also \Cref{tab:failure-greedy-indiv-pareto}.}
& \Fail\tablefootnote{See \Cref{tab:lp-fractional}.} \\

Sorted Pareto Efficiency
& \Pass
& \Pass
& \Fail
& \Fail \\

Generalized Lorenz Efficiency
& \Pass\tablefootnote{Satisfaction depends on the no-ties condition of \Cref{app:axiom-definitions} \citep{kostreva-ogryczak-wierzbicki-2004}.}
& \Pass\tablefootnote{Shown by \citet[Cor.~2]{kostreva-ogryczak-wierzbicki-2004} for any strictly concave, increasing utility transformation.}
& \Fail
& \Fail \\

Egalitarian--Utilitarian Efficiency
& \Pass
& \Fail\tablefootnote{\Cref{tab:egal-util-strict} is a counterexample at \(\kappa=\ln 1.5\): \ExactP{} selects \(a_2\), while \(a_1\) has greater total and minimum utility.}
& \Fail
& \Fail\tablefootnote{See \Cref{tab:lp-fractional}.} \\

Non-radical Utilitarianism
& \Fail\tablefootnote{See \Cref{app:exact-nru}.}
& \Fail\tablefootnote{See \Cref{app:exactp-nru}.}
& \Fail
& \Fail \\
\hline
\end{tabular}
\caption{Performance of \textsc{CC} voting algorithms against social choice axioms.}
\label{tab:voting-axioms}
\end{table*}

\subsection{Proofs of Axiom Satisfaction and Implications}
\label{app:axiom-proofs}
We first prove the implications among efficiency axioms stated in \Cref{app:axiom-definitions}, then prove the axioms satisfied by \Exact{}.
Throughout, a solution is a pair $(W,\omega)$ with $|W|=k$ and $\omega:N\to W$, and $u_\omega\in\mathbb{R}_{\ge0}^n$ is the utility vector of \Cref{app:axiom-definitions}.
As in \Cref{app:axiom-definitions}, we assume the no-ties condition, under which each algorithm's output is unique.

\subsubsection{Axiom implications} \label{app:axiom-implications}
We use the dominance relations defined in \Cref{app:axiom-definitions}, and say that a solution satisfies the corresponding efficiency axiom when no $\omega'$ dominates it in that sense.

\paragraph{Lemma (monotone order statistics)} If $U_{i,\omega'(i)}\ge U_{i,\omega(i)}$ for all $i$, then $u_{\omega',(\ell)}\ge u_{\omega,(\ell)}$ for all $\ell$.
Using the minimax form $u_{\omega,(\ell)}=\min_{|S|=\ell}\max_{i\in S}U_{i,\omega(i)}$, every set $S$ satisfies $\max_{i\in S}U_{i,\omega'(i)}\ge\max_{i\in S}U_{i,\omega(i)}$, so the minimum over $S$ inherits the inequality.

\paragraph{Proposition 1 (Generalized Lorenz Efficiency $\Rightarrow$ Sorted Pareto Efficiency)} Suppose, for contradiction, that $\omega$ satisfies Generalized Lorenz Efficiency but violates Sorted Pareto Efficiency.
Then some $\omega'$ sorted-Pareto-dominates $u_\omega$, i.e.\ $u_{\omega',(\ell)}\ge u_{\omega,(\ell)}$ for all $\ell$, with $u_{\omega',(\ell_0)}>u_{\omega,(\ell_0)}$ for some $\ell_0$.
Grant the anonymized voter in each sorted position $\ell$ the amount $u_{\omega',(\ell)}-u_{\omega,(\ell)}\ge0$; these grants turn $u_\omega$ into $u_{\omega'}$, and the grant at $\ell_0$ is positive, so the series is non-empty.
Hence $u_{\omega'}$ generalized-Lorenz-dominates $u_\omega$, contradicting Generalized Lorenz Efficiency.

\paragraph{Proposition 2 (Sorted Pareto Efficiency $\Rightarrow$ Individual Pareto Efficiency)} Suppose, for contradiction, that $\omega$ satisfies Sorted Pareto Efficiency but violates Individual Pareto Efficiency.
Then some $\omega'$ Pareto-dominates $u_\omega$: $U_{i,\omega'(i)}\ge U_{i,\omega(i)}$ for all $i$, with at least one strict inequality and hence strictly greater total utility.
By the Lemma, $u_{\omega',(\ell)}\ge u_{\omega,(\ell)}$ for all $\ell$; since sorting preserves the sum, the strictly greater total forces $u_{\omega',(\ell)}>u_{\omega,(\ell)}$ for some $\ell$.
Hence $u_{\omega'}$ sorted-Pareto-dominates $u_\omega$, contradicting Sorted Pareto Efficiency.

\subsubsection{\Exact{}} \label{app:exact-axiom-proofs}
\Exact{} returns the slate $W^\star$ maximizing total utility $T(W):=\sum_i\max_{j\in W}U_{ij}$, with the assignment $\omega^\star$ of each voter to their favorite member of $W^\star$; let $T^\star=T(W^\star)$.

\paragraph{Independence of Common Scale} For $c>0$, replacing $U$ by $cU$ replaces $T(W)$ by $cT(W)$ for every $W$, preserving the maximizer; positive scaling also preserves each voter's within-slate preference order, so $\omega$ is unchanged.

\paragraph{Symmetry} $T$ is built from sums and maxima of utility entries, so relabeling voters or candidates permutes the set of optimal solutions identically.
Under the no-ties condition (\Cref{app:axiom-definitions}) this set is a singleton: the optimal slate is unique, as is each voter's favorite member of it.
Any correct exact solver returns this unique optimum, and with no alternative optima the result cannot depend on the solver's internal ordering of variables or constraints; only ties, which the no-ties condition excludes, could introduce such dependence.
Hence permuting $U$ permutes the output identically, leaving $\omega$ unchanged as a map.

\paragraph{Monotonicity} If $a\in W^\star$ and we raise $U_{ia}$, then $T$ is unchanged on slates omitting $a$ and weakly increased on $W^\star$, so $W^\star$ still beats every $a$-free slate and any slate beating it contains $a$; thus $a$ stays a winner.
If $a\notin W^\star$ and we lower $U_{ia}$, then $T(W^\star)$ is unchanged while every slate containing $a$ weakly decreases, so $a$ stays a loser.

\paragraph{Egalitarian--Utilitarian Efficiency} No solution exceeds $T^\star$ in total utility, so none has both greater total and greater minimum utility.

\paragraph{Generalized Lorenz Efficiency} The final generalized Lorenz ordinate $\mathrm{GL}_n(\omega)$ (\Cref{app:axiom-definitions}) equals the total utility of $\omega$, so $\mathrm{GL}_n(\omega^\star)=T^\star$.
An assignment $\omega'$ generalized-Lorenz-dominating $\omega^\star$ would have $\mathrm{GL}_n(\omega')\ge T^\star$: if strict, its total exceeds $T^\star$, which is impossible; if equal, it ties $T^\star$, so there is another assignment with equal total utility, which the no-ties condition (\Cref{app:axiom-definitions}) excludes.
Hence no dominator exists.
By Propositions 1 and 2, Sorted Pareto Efficiency and Individual Pareto Efficiency follow.

\subsection{Counterexamples for Axiom Failures}
\label{app:voting-failures}

We give representative counterexamples for the axiom failures in \Cref{tab:voting-axioms}: for \Greedy{} in \Cref{tab:failure-greedy-indiv-pareto}, for \Exact{} and \ExactP{} in \Cref{app:exact-nru,app:exactp-nru}, and for \LP{} in \Cref{app:lp-worst}.
\Cref{app:axiom-discussion} illustrates that Egalitarian--Utilitarian Efficiency may be overly strict in some cases.

\begin{table}[t]
\centering
\begin{tabular}{l|ccc}
\hline
 & $a_1$ & $a_2$ & $a_3$ \\
\hline
Voter 1 & 3 & 0 & 4 \\
Voter 2 & 3 & 3 & 0 \\
Voter 3 & 0 & 2 & 0 \\
\hline
\end{tabular}
\caption{\Greedy{} fails Individual Pareto Efficiency for $k=2$.
The selected slates include \(a_1\), while the only slate satisfying the axiom is \(\{a_2,a_3\}\).}
\label{tab:failure-greedy-indiv-pareto}
\end{table}

\subsubsection{\Exact{} fails Non-radical Utilitarianism}
\label{app:exact-nru}

Because \Exact{} maximizes total utility alone, it can prefer a slate with only slightly higher total utility even when an alternative offers a much larger improvement in minimum utility.
\Cref{tab:failure-exact-nru} gives a simple counterexample for \(k=1\).

\begin{table}[t]
\centering
\begin{tabular}{l|cc}
\hline
 & $a_1$ & $a_2$ \\
\hline
Voter 1 & $4$ & $8/3-\eta$ \\
Voter 2 & $4$ & $8/3-\eta$ \\
Voter 3 & $0$ & $8/3-\eta$ \\
\hline
\end{tabular}
\caption{\Exact{} fails Non-radical Utilitarianism for \(k=1\), for any sufficiently small \(\eta>0\).}
\label{tab:failure-exact-nru}
\end{table}

\Exact{} selects \(a_1\) because its total utility is
\[
4+4+0=8,
\]
while \(a_2\) has total utility
\[
3\left(\frac{8}{3}-\eta\right)=8-3\eta.
\]
However, the minimum utility under \(a_1\) is \(0\), whereas under \(a_2\) it is
\[
\frac{8}{3}-\eta.
\]
Thus, moving from \(a_1\) to \(a_2\) sacrifices only
\[
\delta=3\eta
\]
in total utility while improving the minimum utility by
\[
\epsilon=\frac{8}{3}-\eta.
\]
The ratio
\[
\frac{\epsilon}{\delta}
=
\frac{\frac{8}{3}-\eta}{3\eta}
\]
can be made arbitrarily large by taking \(\eta\) arbitrarily small.
Therefore, \Exact{} violates Non-radical Utilitarianism.

\subsubsection{\ExactP{} fails Non-radical Utilitarianism}
\label{app:exactp-nru}
The Kolm--Pollak transformation does not repair this failure.
\ExactP{} maximizes the \emph{transformed} total $\sum_i f(U_{i,\omega(i)})$, and because $f$ is concave it can still reject an alternative slate that is essentially tied in raw total utility but substantially better in raw minimum utility.
Since $f$ is a positive affine transformation of $-e^{-\kappa u}$, \ExactP{} equivalently selects the slate minimizing the cost $\sum_i e^{-\kappa U_{i,\omega(i)}}$.
\Cref{tab:failure-exactp-nru} gives a counterexample for $k=1$ and any $\kappa>0$, where $G\ge e^{\kappa}/2$ is an integer and $\delta\in(0,1)$ is a free parameter.
\begin{table}[t]
\centering
\begin{tabular}{l|c|cc}
\hline
 & Count & $a_1$ & $a_2$ \\
\hline
Voter 1 & $1$ & $0$ & $1$ \\
Droppers & $2G+1$ & $2$ & $1$ \\
Gainers & $G-1$ & $2$ & $4$ \\
Last gainer & $1$ & $2$ & $4-\delta$ \\
\hline
\end{tabular}
\caption{Counterexample showing that \ExactP{} fails Non-radical Utilitarianism for \(k=1\) and any \(\kappa>0\), with \(3G+2\) voters for an integer \(G\ge e^{\kappa}/2\) and any \(\delta\in(0,1)\).}
\label{tab:failure-exactp-nru}
\end{table}
Writing \(x=e^{-\kappa}\in(0,1)\), the costs are
\[
C(a_1)=1+(3G+1)x^2,
\]
\[
\begin{aligned}
C(a_2)&=(2G+2)x+(G-1)x^4+x^{4-\delta}\\
&\ge(2G+2)x+Gx^4,
\end{aligned}
\]
so
\[
\begin{aligned}
C(a_2)-C(a_1)&\ge(2G+2)x-(3G+1)x^2+Gx^4-1\\
&=(1-x)^2\bigl(Gx(2+x)-1\bigr).
\end{aligned}
\]
This is positive whenever \(G>e^{\kappa}/(2+e^{-\kappa})\), which holds for \(G\ge e^{\kappa}/2\), so \ExactP{} selects \(a_1\).
Intuitively, the droppers lose utility where \(f\) is steep, which outweighs the gain of the worst-off voter, while the gainers recover the lost total where \(f\) is nearly flat.

The raw total utilities are
\[
\underbrace{0+2(2G+1)+2G}_{a_1}=6G+2,
\]
\[
\underbrace{1+(2G+1)+4G-\delta}_{a_2}=6G+2-\delta,
\]
and the raw minimum utilities are \(0\) under \(a_1\) and \(1\) under \(a_2\).
Moving from \(a_1\) to \(a_2\) therefore sacrifices only \(\delta\) in total utility while improving the minimum utility by \(\epsilon=1\).
The ratio \(\epsilon/\delta=1/\delta\) can be made arbitrarily large by taking \(\delta\) arbitrarily small, with all utilities in \(\{0,1,2,4\}\) regardless of \(\kappa\).
Therefore \ExactP{} violates Non-radical Utilitarianism for all \(\kappa>0\).

The electorate must grow with \(\kappa\) in any such counterexample: if \ExactP{} selects a slate with minimum utility \(u_{\mathrm{min}}\) over one with minimum utility at least \(u_{\mathrm{min}}+\epsilon\), then \(e^{-\kappa u_{\mathrm{min}}}\le\sum_i e^{-\kappa U_{i,\omega(i)}}\le n\,e^{-\kappa(u_{\mathrm{min}}+\epsilon)}\), so \(n\ge e^{\kappa\epsilon}\).
This is expected of any scalar inequality-averse objective: an arbitrarily large \(\epsilon/\delta\) tradeoff amounts to lexicographic priority for the worst-off voter, which is instead obtained by lexicographic maximin optimization \citep{luss-1999, kostreva-ogryczak-wierzbicki-2004}.

\subsubsection{\ExactP{} fails Independence of Common Scale}
\label{app:exactp-ics}

This failure is a known property of the Kolm--Pollak EDE \citep{kolm-1976, blackorby-donaldson-1980}.
A counterpart to this EDE is the Atkinson family \citep{atkinson-1970}, which satisfies Independence of Common Scale, but fails a similar axiom of Independence of Common Shift: adding a constant to all utilities never changes $\omega$.
\ExactP{} satisfies this axiom \citep{blackorby-donaldson-1980}.

\subsubsection{Worst-Case Behavior of \LP{}}
\label{app:lp-worst}

Unlike \Exact{}, the LP relaxation can have a \emph{strictly fractional} optimum.
The subsequent rounding step of selecting the $k$ candidates with the largest $x_j$ is then sensitive both to the tie-breaking rule and to small perturbations of the utility matrix.
Importantly, if the fractional optimum assigns equal weights to all statements, \LP{} does not provide any useful information and can end up selecting the worst possible slate.

\begin{table}[t]
\centering
\begin{tabular}{l|cccc}
\hline
 & $a_1$ & $a_2$ & $a_3$ & $a_4$ \\
\hline
Voter 1 & 3.61 & 3.45 & 0.47 & 1.78 \\
Voter 2 & 2.32 & 0.53 & 0.38 & 1.74 \\
Voter 3 & 0.37 & 3.06 & 1.72 & 3.37 \\
Voter 4 & 1.09 & 0.39 & 3.97 & 2.19 \\
\hline
\end{tabular}
\caption{Utility matrix with $k=2$ whose LP relaxation has a strictly fractional optimum.
\LP{} selects $\{a_1,a_2\}$, which is Pareto-dominated by $\{a_1,a_4\}$.}
\label{tab:lp-fractional}
\end{table}

\Cref{tab:lp-fractional} gives a utility matrix with $k=2$ that exhibits this behavior.
For this matrix every integral $2$-slate has total utility at most $11.62$ (attained by $\{a_1,a_3\}$), whereas the fractional point $x=(\tfrac12,\tfrac12,\tfrac12,\tfrac12)$ attains $11.855$: each voter then receives half of each of their two highest utilities.
The LP optimum is therefore this fully symmetric fractional point.
Because all $x_j$ are equal, the rounding step breaks ties by candidate order and returns $\{a_1,a_2\}$, with utility vector $(3.61,2.32,3.06,1.09)$.

This slate is Pareto-dominated by $\{a_1,a_4\}$, whose utility vector $(3.61,2.32,3.37,2.19)$ is weakly larger for every voter and strictly larger for voters 3 and 4.
Hence \LP{} violates Individual Pareto Efficiency, and therefore also Sorted Pareto Efficiency and Generalized Lorenz Efficiency (and Egalitarian--Utilitarian Efficiency, since $\{a_1,a_4\}$ has both higher total and higher minimum utility).
The same example shows why \LP{} violates Symmetry: the optimal $x$ is invariant under relabeling the candidates, so the selected slate is fixed entirely by the tie-breaking rule, and relabeling the candidates changes the outcome.

\LP{} also fails Monotonicity.
\Cref{tab:lp-monotonicity} gives a utility matrix, again with $k=2$, for which the LP optimum is initially integral, $x=(0,1,1,0)$, so \LP{} selects $\{a_2,a_3\}$.
Now increase voter 1's score for the winning candidate $a_3$ from $0.04$ to $1.5$.
This lifts the value of the symmetric fractional point above that of every integral slate ($11.46$ versus $11.33$), so the LP optimum becomes $x=(\tfrac12,\tfrac12,\tfrac12,\tfrac12)$ and rounding returns $\{a_1,a_2\}$.
The candidate $a_3$ is dropped from the winning slate even though a voter's score for it \emph{increased}; hence \LP{} violates Monotonicity.

\begin{table}[t]
\centering
\begin{tabular}{l|cccc}
\hline
 & $a_1$ & $a_2$ & $a_3$ & $a_4$ \\
\hline
Voter 1 & 1.14 & 2.05 & 0.04 & 0.68 \\
Voter 2 & 3.09 & 3.45 & 0.72 & 0.71 \\
Voter 3 & 3.68 & 0.11 & 3.60 & 0.17 \\
Voter 4 & 0.05 & 1.02 & 2.23 & 3.32 \\
\hline
\end{tabular}
\caption{Utility matrix with $k=2$ showing that \LP{} fails Monotonicity.
As shown, the LP optimum is integral and \LP{} selects $\{a_2,a_3\}$.
Raising $U_{1,a_3}$ from $0.04$ to $1.5$ makes the LP optimum the fractional point $x_j=\tfrac12$, after which \LP{} selects $\{a_1,a_2\}$: the winning candidate $a_3$ is dropped despite an increase in its score.}
\label{tab:lp-monotonicity}
\end{table}

\subsection{Discussion}
\label{app:axiom-discussion}

\Exact{} satisfies every axiom we consider except Non-radical Utilitarianism, while the polynomial-time \Greedy{} and \LP{} fail most of them, despite performing competitively on the social welfare functions (\Cref{sec:voting-results}).
Applying the Kolm--Pollak transformation to \Exact{} leads to strictly worse axiomatic properties, which may be worth the ability to smoothly scale towards more egalitarian outcomes in expectation.

\paragraph{Limitations of Non-radical Utilitarianism}
This axiom is an attempt to make a minimally restrictive illustration of a limitation of a pure utilitarian objective function.
A voting algorithm should not prefer to make an arbitrarily large sacrifice in other valuable SWFs for a marginal gain in total utility.
However, the choice of minimum utility as the egalitarian SWF imposes a subjective judgment inconsistent with other choices of SWF \citep{atkinson-1970}.
There are utility matrices, such as the example in Table~\ref{tab:egal-util-strict}, where an assignment that violates the axiom may yet be reasonably preferred on egalitarian grounds.
This axiom is overly constraining.

Additionally, none of the tested voting algorithms satisfy this axiom despite the Kolm--Pollak transformation being implemented specifically to achieve more egalitarian outcomes.
Overall, this axiom is of limited value towards its design objective of distinguishing voting algorithms that make extreme egalitarian sacrifices in optimization of a utilitarian objective.

\begin{table}[t]
\centering
\begin{tabular}{l|cc}
\hline
 & $a_1$ & $a_2$ \\
\hline
Voter 1 & 0.01 & 0 \\
Voter 2 & 0.01 & 1 \\
Voter 3 & 2 & 1 \\
\hline
\end{tabular}
\caption{Example utility matrix demonstrating the strictness of Egalitarian--Utilitarian Efficiency.
For \(k=1\), only \(a_1\) satisfies the axiom, while \(a_2\) may nevertheless be judged more egalitarian and preferred.
It is also a counterexample showing that \ExactP{} fails the axiom at \(\kappa=\ln 1.5\), since \ExactP{} selects \(a_2\).}
\label{tab:egal-util-strict}
\end{table}

\section{Contributions of Generators}
\label{app:statement-origin}

This appendix reports which statement generation methods contributed the finally selected statements in GenerativeCC.

\subsection{Statement Origin in GenerativeCC}

Across ten runs, we generate a slate of 5 statements per run, for a total of 50 selected statements.
Aggregating across runs, the selected statements were generated by:
\begin{itemize}
    \item Single-statement generator (on clusters of voters): 21
    \item Batch generator (on clusters of voters): 19
    \item Single-statement generator (on all voters): 5
    \item Batch generator (on all voters): 5
\end{itemize}

These counts show that all generation methods contribute to the final slates rather than one method dominating completely.
(For a description of the generation methods, refer to \Cref{sec:statement-generation}.)

\section{Confounding Variable Analysis}
\label{app:model-drift}

This appendix examines whether model drift or differences in line endings could affect our results.
\Cref{tab:confounder-systems} summarizes which results are potentially affected.
The GenerativeCC runs and the earlier baseline runs (\Cref{app:embedding-ablation-details}) were produced between May and August 2025, while
the baseline runs of \Cref{fig:swf-main,fig:mth-happiest-main} are from 2026.
Due to the long interval between their LLM calls, there is an elevated risk of model drift confounding comparisons.
Additionally, the baseline data in \Cref{fig:scalar-metrics-embeddings,fig:mth-happiest-embeddings} were generated using CRLF line endings in some prompts rather than LF line endings.
If line endings meaningfully affect the behavior of LLM elements of the pipeline, this could also be a confounder.

\begin{table*}[t]
\centering
\begin{tabular}{llll}
\hline
System & Results & LLM calls made & Line endings \\
\hline
GenerativeCC & all & May--Aug.\ 2025 & LF \\
Baseline & \Cref{fig:swf-main,fig:mth-happiest-main,fig:sfws-voting-algs,fig:statement-ablation-comparison} & 2026 & LF \\
Baseline & \Cref{fig:scalar-metrics-embeddings,fig:mth-happiest-embeddings} & May--Aug.\ 2025 & CRLF \\
\hline
\end{tabular}
\caption{The timing of each system's LLM calls, and the line endings of their prompts.}
\label{tab:confounder-systems}
\end{table*}

\subsection{Model drift}
\label{app:drift}

Even a fixed model snapshot served through an API can behave differently over time, for example through changes to the serving infrastructure \citep{anthropic2025postmortem}; the performance of \texttt{gpt-4o-2024-08-06}, the model used for our generative queries, has been shown to vary with the time of day and week \citep{tschisgale2026periodicity}.
OpenAI may thus have changed how our snapshots are served between 2025 and 2026, introducing model drift.
We test whether an LLM call made in 2026 behaves like one more call from 2025, for every type of call whose outputs enter a comparison between the two periods.
Each sampled 2025 call is repeated in 2026.

\paragraph{Reference: variance within 2025.}
Since the models are nondeterministic, we compare the differences between 2025 and 2026 outputs with the differences between 2025 outputs of the same prompt.
For scores of candidate statements, such repeated prompts are rare: only four candidate statements appear in more than one of the 15 earlier baseline runs, giving 400 (voter, statement) cells scored twice.
\textbf{Four statements are too few to measure the variance of these scores.}
For nearest-neighbor searches, 1{,}453 (voter, summary) pairs, covering 33 summaries, were scored in two different runs.
For generation, three of the baseline's generators received identical inputs in the first round of all 15 runs: the two prompted with the opinions of all voters, at temperatures 0 and 1, and the one prompted with a random subsample of five opinions, which is the same in every run.
We measure the variance of each one's 15 outputs by their mean pairwise cosine distance between \texttt{text-embedding-3-small} embeddings, a proxy measurement of the semantic variance among generated statements (2025 rows of \Cref{tab:model-drift-generation}).

\paragraph{Discriminative queries.}
We create three samples of 2025 discriminative queries and repeat them in 2026:
\begin{itemize}
    \item \emph{Baseline candidates} (300 scores): scores for candidate statements in the 15 earlier baseline runs, covering all six generators and all five rounds.
    The sample consists of 100 of the 400 cells scored twice in 2025, and 200 further cells, 50 from each bin of the 2025 score (\(<2\), \(2\)--\(3\), \(3\)--\(3.5\), \(>3.5\)).
    \item \emph{GenerativeCC candidates} (192 scores): cells of the 10 GenerativeCC utility matrices, stratified by the same bins.
    \item \emph{Nearest-neighbor search} (152 scores): the baseline's discriminative queries scoring another participant's summary, parsed from the logs of the earlier baseline runs and stratified by the same bins.
\end{itemize}
The queries of the earlier baseline runs are repeated with their CRLF line endings, and those of GenerativeCC with LF (\Cref{tab:confounder-systems}).
Equal numbers of scores per bin do not match the distribution of 2025 scores: among all 27{,}000 scores for candidate statements in the 15 earlier baseline runs, 49\% are above \(3.5\) and 2\% below \(2\), whereas among all 10{,}275 logged nearest-neighbor searches, 33\% are below \(2\).
We therefore compute each estimate as a weighted mean of its values within the bins, weighting each bin by its share of all 2025 scores of the same type, so that estimates describe all 2025 scores of a type rather than the sample.

\Cref{tab:model-drift-ratings} shows the bias, the mean difference between the 2026 and 2025 scores, with 95\% bootstrap confidence intervals from 2{,}000 resamples.
\textbf{None of the three types of scores shows a detectable bias.}

\begin{table}[t]
\centering
\begin{tabular}{lcc}
\hline
Score type & \(n\) & \makecell{Bias\\(95\% CI)} \\
\hline
\makecell[l]{Baseline\\candidates} & 300 & \makecell{\(+0.002\)\\\([-0.017, +0.021]\)} \\
\hline
\makecell[l]{GenerativeCC\\candidates} & 192 & \makecell{\(-0.005\)\\\([-0.026, +0.018]\)} \\
\hline
\makecell[l]{Nearest-neighbor\\search} & 152 & \makecell{\(+0.031\)\\\([-0.019, +0.084]\)} \\
\hline
\end{tabular}
\caption{Bias: mean difference between 2026 scores repeating 2025 queries and the original 2025 scores (2026 \(-\) 2025), on the \(0\)--\(4\) scale, weighted to the population distribution of 2025 scores, with 95\% bootstrap confidence intervals.}
\label{tab:model-drift-ratings}
\end{table}

\begin{table}[t]
\centering
\begin{tabular}{lcc}
\hline
Calls made & CRLF & LF \\
\hline
\multicolumn{3}{l}{\emph{All voters, temperature 0}} \\
2025 & \(0.139\) & \\
2026 & \(0.004\) & \(0.006\) \\
\hline
\multicolumn{3}{l}{\emph{All voters, temperature 1}} \\
2025 & \(0.148\) & \\
2026 & \(0.145\) & \(0.089\) \\
\hline
\multicolumn{3}{l}{\emph{Subsample of five voters}} \\
2025 & \(0.024\) & \\
2026 & \(0.016\) & \(0.016\) \\
\hline
\end{tabular}
\caption{Variance of the first-round outputs of the three generators with identical first-round inputs in every run: mean pairwise cosine distance between the embeddings of 15 outputs (30 for 2026 LF), by the year of the queries and the line endings of their prompts. The 2025 outputs come from the earlier baseline runs, and 15 of the 2026 LF outputs from the baseline runs of \Cref{fig:swf-main,fig:mth-happiest-main}. Blank cells have no outputs.}
\label{tab:model-drift-generation}
\end{table}

\begin{table*}[t]
\centering
\begin{tabular}{lccccc}
\hline
& \multicolumn{2}{c}{Variance} & Mean distance & \multicolumn{2}{c}{\(p\)} \\
Generator & 2025 & 2026 & between groups & Variance & Bias \\
\hline
All voters, temperature 0 & \(0.139\) & \(0.004\) & \(0.104\) & \(<0.001\) & \(<0.001\) \\
All voters, temperature 1 & \(0.148\) & \(0.145\) & \(0.144\) & \(0.93\) & \(0.92\) \\
Subsample of five voters & \(0.024\) & \(0.016\) & \(0.021\) & \(0.007\) & \(0.12\) \\
\hline
\end{tabular}
\caption{Tests of drift between 2025 and 2026 in the first-round outputs of \Cref{tab:model-drift-generation} with CRLF prompts, 15 outputs per group. \emph{Variance}: mean pairwise cosine distance within a group. \emph{Mean distance between groups}: mean distance between a 2026 output and a 2025 output. \emph{Variance \(p\)}: two-sided permutation test of whether the two variances differ. \emph{Bias \(p\)}: two-sided permutation test of whether the mean distance between groups differs from the variance of the 2025 outputs, which it would not if the outputs of the two groups were exchangeable. All tests use 20{,}000 permutations of the group labels.}
\label{tab:model-drift-generation-tests}
\end{table*}

\begin{table*}[t]
\centering
\begin{tabular}{lccccc}
\hline
& \multicolumn{2}{c}{Variance} & Mean distance & \multicolumn{2}{c}{\(p\)} \\
Generator & CRLF & LF & between groups & Variance & Bias \\
\hline
All voters, temperature 0 & \(0.004\) & \(0.006\) & \(0.006\) & \(0.003\) & \(0.006\) \\
All voters, temperature 1 & \(0.145\) & \(0.089\) & \(0.123\) & \(0.050\) & \(0.13\) \\
Subsample of five voters & \(0.016\) & \(0.016\) & \(0.027\) & \(0.88\) & \(0.002\) \\
\hline
\end{tabular}
\caption{Tests of line endings, CRLF vs.\ LF, in the 2026 first-round outputs of \Cref{tab:model-drift-generation}, with 15 CRLF and 30 LF outputs per generator. Columns as in \Cref{tab:model-drift-generation-tests}, with CRLF in place of 2025: the bias test compares the mean distance between groups with the variance of the CRLF outputs.}
\label{tab:line-endings-generation-tests}
\end{table*}

\textbf{For scores of candidate statements, we therefore cannot tell whether the variance of the scores changed.}
For nearest-neighbor searches, whose reference covers 33 summaries, we compare variances by the \emph{spread ratio}: the mean squared difference between the 2026 and 2025 scores divided by that between two 2025 scores, combined over bins with population weights.
A ratio of \(1\) means that a 2026 score varies around a 2025 score exactly as much as another 2025 score would.
The ratio is \(2.03\), with a 95\% confidence interval of \([1.05, 3.62]\) from resampling the scored summaries, since scores for the same summary are not independent.
So \textbf{2026 nearest-neighbor searches have higher variance than 2025 ones}.

\paragraph{Generative queries.}
We use two sets of 2026 generative queries.
First, we repeat the first-round generative queries of the three generators with identical first-round inputs 15 times each, with the exact 2025 messages and parameters, and compare their outputs with the 15 outputs of 2025 by cosine distance.
Second, we repeat 24 logged generative queries of the 2025 runs, four from each of the six generators of the baseline, spread over rounds, each twice with the exact logged messages and parameters (48 queries).
Since most of these queries have only one 2025 output, we use them only to compare quality and format: six fixed voters score each 2025 output and both 2026 outputs, with all scores made in 2026 so that drift of the scorer cancels.

\Cref{tab:model-drift-generation} shows the variance of the first-round outputs, and \Cref{tab:model-drift-generation-tests} the tests of drift.
\begin{itemize}
    \item \emph{Variance among runs.}
    \textbf{Generation has much lower variance among runs in 2026 than in 2025 at temperature 0, and somewhat lower variance for the subsampling generator}, with the prompts held fixed.
    At temperature 1, we detect no difference (\(0.145\) vs.\ \(0.148\), \(p = 0.93\)).
    \item \emph{Bias.}
    With the prompts held fixed, the 2026 outputs are no farther from the 2025 outputs than 2025 outputs are from each other for any generator, and at temperature 0 they are closer.
    The lower variance of 2026 outputs explains why they can be closer: outputs concentrated among the 2025 outputs have a smaller mean distance to them than these have to each other.
    So \textbf{the 2026 output distribution lies within the spread of the 2025 output distribution}.
    It is possible that the 2026 distribution is biased relative to the 2025 distribution, where the 2026 distribution lies mostly inside the 2025 distribution, but the sample sizes are too small to detect this.
    \item \emph{Quality.}
    Mean agreement with 2026 outputs differs from that with 2025 outputs by \(+0.06\) \([-0.02, +0.16]\), with \textbf{no detectable bias}.
    Two 2026 outputs of the same prompt differ by a mean of \(0.06\).
    \item \emph{Format.}
    \textbf{The mean response lengths are similar} (71--86 words per generator in 2025, 71--85 in 2026).
\end{itemize}

\subsection{Line endings}
\label{app:line-endings}

All results in the paper use prompts with LF line endings, except the two baseline series of the similarity measure ablation (\Cref{fig:scalar-metrics-embeddings,fig:mth-happiest-embeddings}), whose runs used CRLF.

\paragraph{Scoring.}
A scoring prompt contains a voter's opinion and the scored statement.
We re-score 40 cells of the GenerativeCC utility matrices, 10 from each utility bin, in 2026 with each combination of line endings in the opinion and in the statement.
All-LF prompts reproduce the 2025 scores best, with a bias of \(-0.002\) \([-0.047, +0.044]\) and a mean absolute difference of \(0.085\), compared with \(0.116\) to \(0.159\) for the other combinations, so we infer that GenerativeCC used LF.
A second sample of 120 cells of the GenerativeCC variant with the similarity measure of \citet{fish-v2}, scored with all-CRLF and all-LF prompts, gives the same result, with mean absolute differences of \(0.100\) for LF and \(0.114\) for CRLF.
Prompts formatted as in the earlier baseline runs, with CRLF opinions and LF statements, score \textbf{\(0.073\) \([0.010, 0.134]\) higher than all-LF prompts}, weighted to the distribution of GenerativeCC scores; the difference is largest for scores below \(2\) (\(+0.27\)).
These estimates come from 40 cells only.

\paragraph{Generation.}
For the three generators with identical first-round inputs, we compare the 15 2026 outputs with CRLF prompts (\Cref{app:drift}) with 30 2026 outputs with LF prompts: the first-round outputs of the 15 baseline runs of \Cref{fig:swf-main,fig:mth-happiest-main} and 15 further queries (\Cref{tab:model-drift-generation,tab:line-endings-generation-tests}).
At temperature 1, LF outputs have lower variance than CRLF outputs (\(0.089\) vs.\ \(0.145\), \(p = 0.050\)).
At temperature 0, the variances differ only negligibly (\(0.006\) vs.\ \(0.004\)), and for the subsampling generator not at all.
Line endings change the content of the subsampling generator's outputs: an LF output is farther from the CRLF outputs (\(0.027\)) than these are from each other (\(0.016\), \(p = 0.002\)).
For the other generators, we detect no such difference beyond a negligible one at temperature 0 (\(0.006\) vs.\ \(0.004\)).
So \textbf{line endings shift the content of the subsampling generator's outputs, and may lower the variance of the outputs at temperature 1}.

\subsection{Implications for the results}

\paragraph{\Cref{fig:swf-main,fig:mth-happiest-main}.}
Both systems use LF prompts, so line endings do not confound this comparison.
The LLM calls of the two systems come from different periods, but we detect no bias in any type of score, nor in the content or quality of generated statements.
This includes the scores for GenerativeCC candidates, which are repeated with LF prompts, the format of the baseline's 2026 scores.
The detected differences in variance affect only the baseline, in three ways:
\begin{itemize}
    \item \emph{Scores for candidate statements.}
    We cannot tell whether their variance changed.
    The baseline selects statements and assigns voters using the same scores that it reports as utilities.
    Statements whose scores are high due to noise are more likely to be selected, so \textbf{any additional noise in these scores may inflate the baseline's performance on SWFs}.
    \item \emph{Nearest-neighbor searches.}
    Their higher variance may give the baseline's nearest-neighbor generators less similar groups of voters, which could \textbf{lower the baseline's performance}; we do not measure this effect.
    \item \emph{Generation.}
    Since the baseline of \Cref{fig:swf-main,fig:mth-happiest-main} is a sample of 2026 runs, \textbf{its confidence intervals reflect the lower variance of generation and may be narrower} than those of an equivalent sample of 2025 runs.
\end{itemize}

\paragraph{\Cref{fig:sfws-voting-algs,fig:statement-ablation-comparison}.}
All series except the baseline reuse the 2025 LLM calls of GenerativeCC: the voting algorithms are applied to its utility matrices, and the statement count ablation selects from its generated statements without new LLM calls.
Comparisons among these series are therefore unaffected, and \textbf{their comparisons with the baseline are subject to the same considerations as \Cref{fig:swf-main,fig:mth-happiest-main}}, whose baseline they reuse.

\paragraph{\Cref{fig:scalar-metrics-embeddings,fig:mth-happiest-embeddings}.}
All four series were produced in 2025, so drift does not affect them.
Both baseline series used CRLF and both GenerativeCC series LF, so the comparisons between the two similarity measures within each system are unaffected.
Between the systems, the CRLF prompts of the baseline series may raise their scores by about \(0.07\), so \textbf{line endings may favor the baseline series over the GenerativeCC series} in these figures.
The CRLF prompts also change the content of some of the baseline's generated statements and may change their variance, with no known effect on its performance.

\paragraph{Other results.}
\Cref{tab:llm-call-comparison} counts LLM calls, and \Cref{app:statement-origin} concerns GenerativeCC alone, so neither is affected.

\end{document}